%% file: main.tex
\documentclass[journal]{IEEEtran}
\usepackage[T1]{fontenc}
\usepackage[utf8]{inputenc}
\usepackage{amsmath,amssymb,amsthm}
\usepackage{graphicx}
\usepackage{booktabs}
\usepackage{array}
\usepackage{enumitem}
\usepackage{cite}
\usepackage{textcomp}
\usepackage[hyphens]{url}
\usepackage{longtable}
\usepackage[hidelinks]{hyperref}
\graphicspath{{./}}
\newtheorem{proposition}{Proposition}
\newcommand{\matrixwidth}{\columnwidth}
\newif\ifwithfamilies
\newif\ifwithllmtab
\newif\ifwithflow
\newif\ifwithreviews
\newif\ifwithwitnesses
\newif\ifwithreport
\newif\ifwithchain
\newif\ifwithsources
\newif\ifwithrolexa
\newif\ifwithcsix
\newif\ifwithbarr
\withfamiliestrue
\withllmtabtrue
\withflowtrue
\withreviewstrue
\withwitnessestrue
\withreporttrue
\withchaintrue
\withsourcestrue
\withrolexatrue
\withcsixtrue
\withbarrtrue
\setlist[description]{leftmargin=0pt,labelindent=0pt,itemsep=1pt,font=\bfseries}
\setlist[enumerate]{itemsep=1pt,topsep=2pt}
\begin{document}

\title{What Does a Passing Data-Quality Test Establish? A Critical Survey of Validation Oracles in Data Pipelines}

\author{Ismail~Gargouri,~Hassan~Reza,~and~Tarek~Elderini%
\thanks{The authors are with the School of Electrical Engineering and Computer Science, University of North Dakota, Grand Forks, ND 58202, USA (e-mail: ismail.gargouri@und.edu; hassan.reza@und.edu; tarek.elderini@und.edu). Corresponding author: Ismail Gargouri. ORCID iDs: I. Gargouri, 0009-0006-4460-0827; H. Reza, 0000-0002-7593-9624; T. Elderini, 0000-0003-2099-0614.}}

\markboth{Gargouri \MakeLowercase{\textit{et al.}}: Validation Oracles in Data Pipelines}{Gargouri \MakeLowercase{\textit{et al.}}: Validation Oracles in Data Pipelines}

\maketitle

\begin{abstract}
\input{abstract}
\end{abstract}


\input{sec/s01_intro}
\input{sec/s02_method}
\input{sec/s03_framework}
\input{sec/s04_taxonomy}
\input{sec/s05_evidence}
\input{sec/s06_witnesses}
\input{sec/s07_llm}
\input{sec/s08_implications}
\input{sec/s09_threats}
\input{sec/s10_conclusion}

\section*{Declarations}
\textbf{Data availability.} The supplementary material is reproduced in the appendices of this preprint. The witness artifact and its execution records, the coding tables (including the criteria table behind Table~\ref{tab:criteria}), the coverage check and the reference check form a supplementary package that is available from the authors on request; the authors will deposit it in a public archive with a persistent identifier at publication.

\textbf{Use of AI systems.} OpenAI Codex (OpenAI; no version logged) performed the first-stage title and abstract screening. Claude Sonnet 5.5 (Anthropic, October 2026) audited the review plan, regraded the literature, assigned the Axis A and evidence-type codes, wrote the artifact script and drafted text and tables; reviews of the draft used the same model family. Claude Opus 5.5 (Anthropic, December 2026) checked the cited references and the added incident sources, ran the OpenAlex coverage check, re-ran the artifact, and condensed and revised this version. Because one model family graded, coded, drafted and reviewed, its errors may be correlated (Section~\ref{sec:threats}). The authors reviewed all AI-assisted output and take full responsibility for the content.

\textbf{Funding.} This research received no specific grant from any funding agency in the public, commercial, or not-for-profit sectors. \textbf{Competing interests.} The authors declare no competing interests.

\clearpage
\onecolumn
\section*{Appendices: Supplementary Material}
\addcontentsline{toc}{section}{Appendices}
\setcounter{section}{0}\setcounter{table}{0}\setcounter{figure}{0}\setcounter{equation}{0}\setcounter{proposition}{0}
\renewcommand{\thesection}{S\arabic{section}}
\renewcommand{\thesectiondis}{S\arabic{section}.}
\renewcommand{\thesubsection}{\thesection.\arabic{subsection}}
\renewcommand{\thesubsectiondis}{\thesection.\arabic{subsection}}
\renewcommand{\thetable}{S\arabic{table}}
\renewcommand{\thefigure}{S\arabic{figure}}
\renewcommand{\theequation}{S\arabic{equation}}
\renewcommand{\theproposition}{S\arabic{proposition}}
\input{app/appendix_body}

\bibliographystyle{IEEEtran}
\bibliography{references}

\end{document}

%% file: abstract.tex
A data pipeline usually ends in a validation step whose result, pass or fail, is read as evidence that the data are fit for use. This article asks what a pass supports. Published incidents show passes next to unfit data, and among the 10 closest reviews, compared on six explicit criteria, none studies what a pass establishes for pipeline data. We report a structured critical review of 250 records on validating pipeline data. Screening and coding were assisted by large language models, with the first author as the single human reviewer and no inter-rater reliability statistic, so counts describe the records read and do not estimate prevalence. A framework separates the consumer requirement, the observation, the acceptance rule and the release policy; two elementary propositions show that a check cannot distinguish datasets that yield the same observation and bound the power of a randomized validator by total variation distance. A two-axis taxonomy, covering the source and authority of expected behavior and the information observed, is applied to the 126 records that could be classified; specified predicates account for 67 of them and structural relations for 10. Eight constructed witnesses in an executable artifact show six conditions under which a pass hides a violation and two under which a check rejects valid data. Of seven studies of generated or inferred validation rules, five name a comparator and two report measured false alarms on valid data.

%% file: sec/s01_intro.tex
\section{Introduction}
\label{sec:intro}

A data pipeline ends in a decision, such as publishing a table or retraining a model, and before it stands a validation step whose result, often the single word pass, is read as evidence that the data are fit for the consumer. This paper asks what the word supports.

In software testing, a test needs an oracle that decides whether observed behavior is correct, and the oracle problem is the difficulty of obtaining one~\cite{Barr2015Oracle}. Data validation tools document how to declare a rule and how to schedule a run~\cite{Schelter2018Deequ,Caveness2020TFDV}, whereas the consumer's question is whether a passing run licenses the claim that the data meet a stated requirement. A SQL check for non-negative amounts that passes when \texttt{NOT(amount >= 0)} returns no row also passes a null amount, which satisfies neither the comparison nor its negation under three-valued logic~\cite{Guagliardo2017SQL}; if every amount must be present, the pass hides a violation (witness C1, Section~\ref{sec:witnesses}).

\textbf{Passes read as fitness.} Published accounts show passing or silent checks next to unfit data. Breck et al.\ give an example that reflects an actual production outage at Google: a code change pinned an integer feature to $-1$ for a slice of the serving data, and because $-1$ was an acceptable value for the feature, the data looked fine to the training code while aggregate model metrics could still look acceptable~\cite{Breck2019Validation}. CrowdStrike's preliminary review of its outage of 19 July 2024 states that one of two content updates passed its content validator despite containing problematic content data, and that the updates were deployed on trust in those checks~\cite{CrowdStrike2024PIR}. In interviews with 53 practitioners, Sambasivan et al.\ found data cascades, compounding downstream effects of data issues, in 92\% and describe them as invisible and delayed~\cite{Sambasivan2021Cascades}. In 498 GitHub repositories, data quality tools were used mostly to check completeness, followed by uniqueness, validity and referential integrity~\cite{Ustunboyacioglu2024Wild}, so a pass there usually concerns those properties alone. In the reviewed corpus, a clinical extract-transform-load (ETL) case that checked about 28 million entries states that its constraint checks cannot be a complete solution for data quality assessment~\cite{Tute2019CIM}. These sources show that the misreading happens and has consequences; none of them measures how often.

\textbf{Comparison with the closest reviews.} We compare the 10 closest secondary studies on six criteria drawn from our research questions and method (Table~\ref{tab:criteria}). \emph{Pass} asks whether a review studies what a passing verdict establishes (RQ2 below), \emph{Source} whether it separates where expected behavior comes from (RQ1), \emph{Pipeline} whether its scope is data in pipelines, \emph{Measured} whether it synthesizes measured detection or false-rejection results (RQ3), \emph{Generated} whether it covers automatically inferred or generated checks (RQ4), and \emph{Search} whether it documents its search. A cell rests on the full text where we could obtain it and on the abstract otherwise, and a supplementary file (\texttt{closest\_reviews\_criteria.csv}) justifies every cell. Barr et al.\ meet \emph{Pass} through the soundness and completeness of oracles, but for software, and Segura et al.\ meet it in part, since a metamorphic relation can hold for a faulty program. The four reviews scoped to pipeline data (Priestley et al., Foidl et al., Arshad et al., Homayouni et al.) take requirements, causes or techniques as their object, and the two we could read in full report no measured detection or false rejection. No review meets both \emph{Pass} and \emph{Pipeline}; that combination is the gap we address.

\begin{table}[!t]
\caption{Closest secondary studies against six criteria. Pass: studies what a pass establishes. Source: separates sources of expected behavior. Pipeline: scope is pipeline data. Measured: synthesizes measured detection or false rejection. Generated: covers inferred or generated checks. Search: documents its search (P: selection criteria only). Y yes, P partly, N no, ? not visible in the abstract; basis f full text, a abstract}
\label{tab:criteria}
\centering\footnotesize
\setlength{\tabcolsep}{4pt}
\begin{tabular}{@{}lccccccc@{}}
\toprule
Study & \rotatebox{90}{Basis} & \rotatebox{90}{Pass} & \rotatebox{90}{Source} & \rotatebox{90}{Pipeline} & \rotatebox{90}{Measured} & \rotatebox{90}{Generated} & \rotatebox{90}{Search} \\
\midrule
Barr et al.~\cite{Barr2015Oracle} & f & Y & Y & N & N & Y & Y \\
Segura et al.~\cite{Segura2016Metamorphic} & f & P & P & N & Y & Y & Y \\
Ehrlinger and W\"o\ss~\cite{Ehrlinger2022Tools} & f & N & P & P & N & N & Y \\
Papastergios et al.~\cite{Papastergios2024OpenSource} & f & N & N & N & N & N & N \\
Papastergios et al.~\cite{Papastergios2025Dimensions} & f & N & N & N & N & N & P \\
Priestley et al.~\cite{Priestley2023Requirements} & a & N & P & Y & ? & ? & ? \\
Foidl et al.~\cite{Foidl2024PipelineQuality} & f & N & N & Y & N & N & Y \\
Arshad et al.~\cite{Arshad2023BigDataTesting} & f & N & P & Y & N & N & Y \\
Homayouni et al.~\cite{Homayouni2019DWTesting} & a & N & ? & Y & ? & ? & ? \\
Rehberger et al.~\cite{Rehberger2026Tools} & f & N & N & N & N & Y & P \\
\midrule
This survey & & Y & Y & Y & Y & Y & Y \\
\bottomrule
\end{tabular}

\end{table}

\begin{description}
\item[RQ1] What sources of expected behavior and what observations do validation approaches for pipeline data use, and how can they be organized?
\item[RQ2] For each approach, what does a pass establish, what does it leave open, and under which assumptions does it support a consumer requirement?
\item[RQ3] What evidence in the reviewed literature measures detection, false rejection and effort, and what kinds of study supply it?
\item[RQ4] How are automated rule and test generation, including generation by large language models, evaluated, and what would a pass of a generated rule establish?
\end{description}

We contribute a framework with two elementary propositions (Section~\ref{sec:framework}), a two-axis taxonomy applied to 126 records of a 250-record set (Section~\ref{sec:taxonomy}), a synthesis of the evidence for eight families of approaches and for generated rules (Sections~\ref{sec:evidence} and~\ref{sec:llm}), and eight constructed witnesses with an executable artifact (Section~\ref{sec:witnesses}). The supplementary material holds the extended text, the full tables and figures, and the list of the 250 included records.

\textbf{Main results.} Of the 250 records, 126 could be classified. Specified predicates are the most common source of expected behavior (67 records), and the observation level is not stated for 43 (34\%). Among the 126, 71 are system papers and 19 empirical studies, so measured evidence on what a pass misses is scarce. The witnesses show six ways in which a pass hides a violation and two in which a check rejects valid data. Of seven studies that infer or generate rules, five name a comparator and two count false alarms on valid data. Where false alarms were measured they were frequent: on one benchmark, TensorFlow Data Validation and Deequ raised them on more than 90\% and more than 20\% of string columns~\cite{Song2021AutoValidate}.

%% file: sec/s02_method.tex
\section{Review Method}
\label{sec:method}

\textbf{Design.} The study is a structured critical review in the typology of Grant and Booth~\cite{Grant2009Typology}; it maps approaches and evaluates what their accepted results warrant, without pooling effects. The protocol (version 0.4, 13 October 2026) was written after the searches, drafted for two human reviewers, amended to single-assessor screening by a language model, and not registered. The study involved no human participants or personal data, so no ethics (institutional review board) approval was required.

\textbf{Search.} The core query was (``data quality'' OR ``data validation'' OR ``data verification'') AND (``data pipeline'' OR ETL OR ELT OR ``data integration'' OR ``database migration'' OR ``ML pipeline'') AND (test* OR validat* OR verif* OR reconcil* OR constraint* OR oracle* OR expectation* OR observability), for 2010 to 2026. IEEE Xplore, Web of Science, SpringerLink (first 1{,}000 of 13{,}007 results) and ScienceDirect were exported (4{,}636 parsed records); the ACM Digital Library could not be batch-exported, Scopus was unavailable, and three further query families were not run (Table~\ifwithsources\ref{tab:sources}\else S2\fi). A landmark list, web searches, backward snowballing and a pilot set added 196 records selected by judgment. After the corpus was frozen, the core query run on OpenAlex (6 December 2026) returned 1{,}275 works, 994 of them not among the 4{,}474 screened records; these enter no count.

\textbf{Selection.} Eligible studies propose, evaluate, survey or formalize a mechanism that validates data produced, moved or transformed by a pipeline, or a transferable oracle concept. Each of three stages had one language-model assessor. OpenAI Codex (no model version logged) screened the 4{,}474 unique records on title and abstract, advancing 786, excluding 941 and leaving 2{,}747 undecided. Claude Sonnet 5.5 regraded the corpus, and 2{,}239 records (50\%) were not read at this stage. A third stage graded the 196 supplementary records without abstracts. The final set holds 250 records, 132 (53\%) of them from supplementary routes: 201 grade A (core) and 49 grade B (adjacent or case evidence); Fig.~\ifwithflow\ref{fig:flow}\else S1\fi\ shows the flow.

\textbf{Human check.} Screening was assisted by language models, with verification by a single human reviewer, the first author. A re-assessment of 499 records is not used as validation evidence, full-text decisions had no human check, no second human reviewer took part, and no inter-rater reliability statistic is reported. Every cited work was checked on 6 December 2026 against Crossref, OpenAlex or arXiv metadata.

\textbf{Coding.} One assessor (Claude Sonnet 5.5) coded Axis A and evidence types in two passes, with no second coder. Of the 250 records, 126 were coded, 108 are not classifiable because they contain no inspectable acceptance rule, and 16 have no retrievable text. The basis was an abstract for 187 records (75\%), selected full-text sections or an extraction entry for 36 (14\%) and the title alone for 27 (11\%).

\ifwithflow
\begin{figure*}[!t]
\centering
\includegraphics[width=\textwidth]{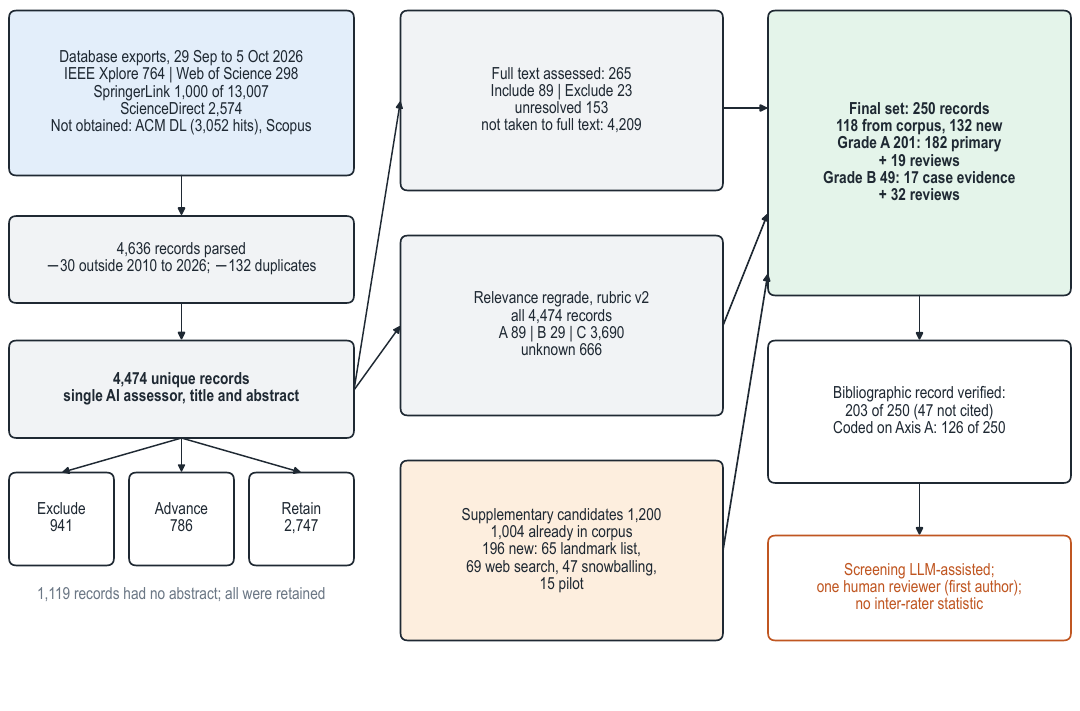}
\caption{Study flow with counts from the screening and grading records. Raw counts of the four exported sources are interface counts. The 250 records of the final set include 118 from the database corpus and 132 from supplementary routes.}
\label{fig:flow}
\end{figure*}
\fi

\ifwithsources
\begin{table}[!t]
\caption{Information sources and access outcome}
\label{tab:sources}
\centering\footnotesize
\begin{tabular}{@{}lrl@{}}
\toprule
Source & Results & Export outcome \\
\midrule
IEEE Xplore & 764 & complete \\
ACM Digital Library & 3{,}052 & not exported \\
Scopus & n/a & no access \\
Web of Science & 298 & complete \\
SpringerLink & 13{,}007 & 1{,}000 exported \\
ScienceDirect & 2{,}574 & complete, adapted query \\
\bottomrule
\end{tabular}
\end{table}
\fi

%% file: sec/s03_framework.tex
\section{Conceptual Framework}
\label{sec:framework}

We use witness C1 as a running example. A consumer needs every amount to be present and non-negative; the check runs \texttt{NOT(amount >= 0)} and passes when no row comes back.

The \textbf{consumer requirement} $R$ is the property the data must have for an identified use; here, every amount is present and at least zero. A \textbf{validation mechanism} (a query, an engine or a library) computes the \textbf{observation}, the information the decision sees; here, the rows the query returns. An \textbf{acceptance rule} maps the observation to an \textbf{outcome}, one of pass, fail, warning, unknown, unavailable and skipped; here, pass if no row is returned. A \textbf{validation oracle} pairs the requirement, or a stated part of it, with the acceptance rule, and a \textbf{release policy} decides what happens after the outcome. A mechanism may compute the wrong observation accurately, and an oracle may encode the wrong requirement faithfully (Fig.~\ifwithchain\ref{fig:chain}\else S2\fi).

To say when a pass supports $R$, write $D$ for a dataset the pipeline could deliver, $R(D)$ for whether it meets the requirement, $K$ for the context given to the check (rules, thresholds, references, lineage), $\varphi(D,K)$ for the observation and $a$ for the acceptance rule. The outcome is
\begin{equation}
P(D)=a\big(\varphi(D,K)\big)\in\Omega,
\label{eq:check}
\end{equation}
where $\Omega$ is the set of six outcomes. No check supports $R$ for every conceivable dataset. A pass supports $R$ only for datasets that meet conditions we are prepared to argue for, such as ``a null means what the rule's author assumed''. We call these datasets the admissible class $\mathcal{A}$, and its conditions must not mention $R$. The inference
\begin{equation}
D\in\mathcal{A}\;\wedge\;P(D)=\text{pass}\;\Rightarrow\;R(D)
\label{eq:inference}
\end{equation}
holds if and only if, for every observation $o$ with $a(o)=\text{pass}$, $R$ is true on all of $\{D\in\mathcal{A}:\varphi(D,K)=o\}$. In the example it fails: a table with a null amount returns no row, so it passes, yet it violates $R$. The condition that would exclude it, that null and type semantics are as intended, we write $A_\text{sem}$. Each such condition is named where it first matters, and Section~\ref{sec:implications} collects all nine.

\begin{proposition}[Indistinguishability]
Let $a$ and $\varphi$ be deterministic. If $D,D'\in\mathcal{A}$ satisfy $\varphi(D,K)=\varphi(D',K)$, $R(D)$ holds and $R(D')$ fails, then $P(D)=P(D')$, so the check either passes the violating $D'$ or does not pass the satisfying $D$.
\end{proposition}

\noindent The proof is one line, since $P$ is a function of $\varphi$. In plain terms, a check sees data only through its observation, so two datasets that look the same to it get the same outcome even when only one meets the requirement. For example, a check that compares the row count and the total of a balance table cannot tell $\{A{:}10,B{:}20\}$ from $\{A{:}20,B{:}10\}$; if the requirement is the right balance for each account, the check either passes the wrong table or fails the right one (witness C2). Running the check more often or more precisely recomputes the same observation and cannot recover the lost distinction. Agreement is not accuracy either: a defect shared by candidate and reference leaves equality intact.

\begin{proposition}[Two-point bound]
Let $O_D$ be the distribution of the observation produced from $D$, including the check's internal randomness, and let $\mathrm{TV}$ denote total variation distance. For any acceptance rule, $|\Pr[\text{accept }D]-\Pr[\text{accept }D']|\le \mathrm{TV}(O_D,O_{D'})$. If $R(D)$ holds, $R(D')$ fails and the validator falsely rejects $D$ with probability at most $\delta$, its detection probability on $D'$ is at most $\delta+\mathrm{TV}(O_D,O_{D'})$.
\end{proposition}

\noindent In plain terms, a check that uses randomness, for example by sampling rows, can separate a good dataset from a bad one only as far as their observations differ in distribution. A defect that rarely reaches the sample cannot be caught often unless good data are also rejected often. As an illustration, let a check sample $n=100$ rows, let its observation depend only on those rows, and let one row in $10{,}000$ differ between $D$ and $D'$. A sample contains a differing row with probability at most $100/10{,}000=0.01$, so $\mathrm{TV}(O_D,O_{D'})\le 0.01$ and the detection probability on $D'$ is at most $\delta+0.01$. The proposition restates the standard relation between level, power and total variation~\cite{Lehmann2005Testing} for validators, and we claim no novelty for it (proofs in Section~S3).

\ifwithchain
\begin{figure*}[!t]
\centering
\includegraphics[width=0.92\textwidth]{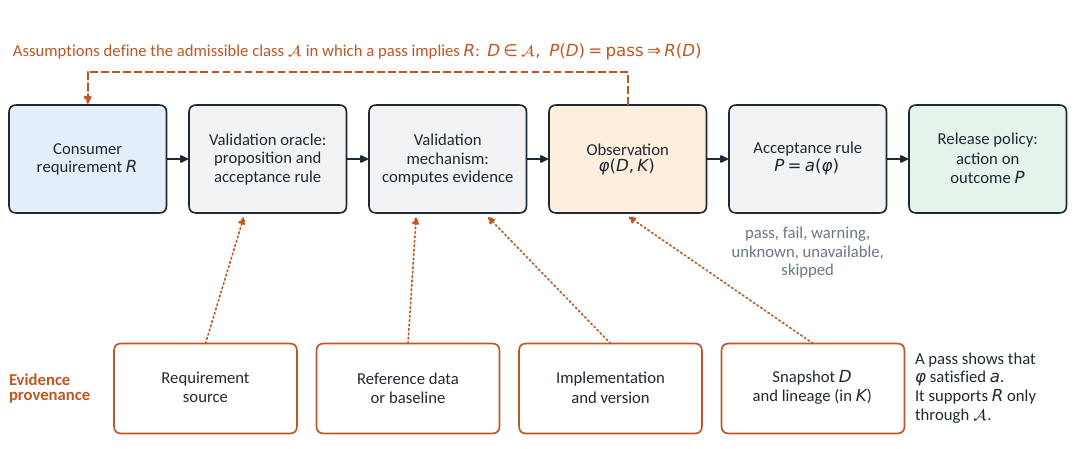}
\caption{Requirement-to-release evidence chain. Assumptions define the admissible class $\mathcal{A}$ in which a pass implies the requirement; provenance inputs determine what the observation and the outcome depend on.}
\label{fig:chain}
\end{figure*}
\fi

\ifwithbarr
\textbf{Relation to the oracle problem.} Weyuker introduced the notion of non-testable programs, for which no practical oracle exists~\cite{Weyuker1982NonTestable}, and Barr et al.\ organize the oracle literature of 694 publications into specified, derived, implicit and human oracles~\cite{Barr2015Oracle}. In their terms a sound oracle never accepts an incorrect behavior, and a complete oracle never rejects a correct one, and they report that an oracle cannot in general be both. Eq.~(\ref{eq:inference}) restates soundness relative to $R$ within $\mathcal{A}$, and false rejection is incompleteness. Staats et al.\ frame the observed variables as the oracle data and note that a sound oracle can miss faults in variables it does not observe~\cite{Staats2011Oracles}; $\varphi$ is the corresponding object here. Voas describes PIE, a dynamic failure-based technique concerned with propagation and sensitivity~\cite{Voas1992PIE}; the same concern applies to which observed quantities expose a defect. Jahangirova et al.\ assess assertion quality through false-positive and false-negative counts on five subjects, which indicates that oracle adequacy can be measured~\cite{Jahangirova2016OracleAssessment}.

The authors assign the categories of Section~\ref{sec:taxonomy} to the classes of Barr et al.\ as follows: A1 is specified; A2 (pseudo-oracle, N-version agreement), A3 (regression against a prior version), A4 (metamorphic) and A5 (invariant inference) are derived. The individual studies do not use that taxonomy. Two points do not map. Generated specifications (A6) have no class of their own, because a model proposes the expectation and the survey of Barr et al.\ predates language-model generation. Implicit oracles, such as a crashing pipeline, are outside Axis A because they require no stated expectation. The human oracle appears in this paper as the authority status of Section~\ref{sec:taxonomy}, not as a source.
\fi

%% file: sec/s04_taxonomy.tex
\section{Taxonomy of Validation Oracles}
\label{sec:taxonomy}

The taxonomy has two axes. Axis A asks where the expected behavior comes from and whether someone entitled to set the requirement has authorized it (Table~\ref{tab:axisA}). Axis B asks how much of the data the observation exposes, from one value to the whole state: scalar (S), aggregate (Ag), marginal (M), joint or relational (J), entity-level (E), multiset (MS), full state (F) or cross-execution (XE). The levels are ordered by information content, but more information does not make a check adequate: a full-state comparison against a corrupted reference may establish less than a small independently governed predicate. Human review is not a source; it moves an expectation from proposal to authorized when the reviewer has the information the decision needs. Of 50 records coded for authority, 30 are authorized, 10 unauthorized proposals and 10 unspecified.

\begin{table*}[!t]
\caption{Axis A: source of expected behavior}
\label{tab:axisA}
\centering\footnotesize
\begin{tabular}{@{}>{\raggedright\arraybackslash}p{2.9cm}>{\raggedright\arraybackslash}p{5.0cm}>{\raggedright\arraybackslash}p{3.7cm}>{\raggedright\arraybackslash}p{4.9cm}@{}}
\toprule
Category & Expected behavior comes from & Authority status & Characteristic authority failure \\
\midrule
A1 specified predicate & A written schema, constraint, contract or business rule & Authorized if the author owned the requirement & Rule encodes a misunderstanding, or the suite is incomplete \\
A2 cross-data reference & A source, replica, peer implementation or reference dataset & Authorized by reference status, rarely stated & Reference shares an error with the candidate \\
A3 historical baseline & Earlier windows, profiles or versions & Unauthorized; inherits the history & History contains the defect \\
A4 structural relation & An invariant or metamorphic relation between executions & Authorized if the relation is justified & Relation holds for a consistently wrong transformation \\
A5 inferred regularity & Constraints or schemas learned from observed data & Proposal until authorized & Sample was faulty or unrepresentative \\
A6 generated specification & Rules proposed from text, metadata, samples or prompts by a model & Proposal until authorized & Rule is plausible, executable and unauthorized \\
\bottomrule
\end{tabular}
\end{table*}

\begin{figure}[!t]
\centering
\includegraphics[width=\matrixwidth]{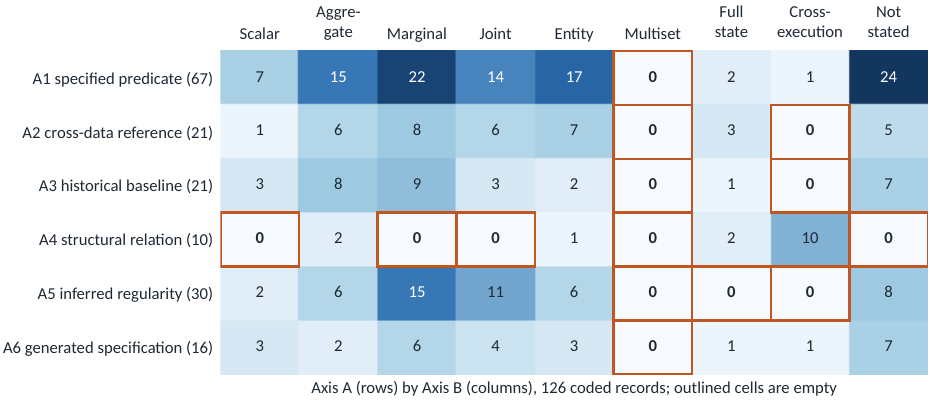}
\caption{Distinct coded records per cell of Axis A by Axis B (126 coded records of 250; single coder). A record with several codes counts once in each cell. Outlined cells are empty.}
\label{fig:matrix}
\end{figure}

Of the 126 coded records, 94 have one Axis A value and 32 several. By distinct records, the sources are A1 for 67, A5 for 30, A2 and A3 for 21 each, A6 for 16 and A4 for 10 (Fig.~\ref{fig:matrix}); the Axis B level is not stated for 43 (34\%). Three observations are hypotheses. Data quality systems, the largest role, are mostly coded A1 (31 of 41), so the size of A1 reflects the corpus more than practice. The Axis B level is not stated for 24 of 67 A1 records and for none of the 10 A4 records, which may reflect what abstracts report. The empty cells are the multiset column (empty partly by construction, since the first pass had no multiset code), A4 with scalar, marginal or joint observations, and A5 and A3 with full state, apart from one A3 record. Table~\ifwithrolexa\ref{tab:rolexa}\else S4\fi\ gives the records by role.

\ifwithrolexa
\begin{table}[!t]
\caption{Coded records by assigned role and Axis A (any position; one record may appear in several columns)}
\label{tab:rolexa}
\centering\footnotesize
\begin{tabular}{@{}lrrrrrrr@{}}
\toprule
Role & n & A1 & A2 & A3 & A4 & A5 & A6 \\
\midrule
Data quality system & 41 & 31 & 3 & 8 & 0 & 16 & 2 \\
ETL testing & 19 & 9 & 9 & 1 & 4 & 1 & 2 \\
Constraint inference & 14 & 6 & 0 & 0 & 0 & 9 & 1 \\
Case evidence & 14 & 10 & 5 & 0 & 0 & 0 & 2 \\
Language-model rules & 9 & 0 & 0 & 0 & 1 & 1 & 9 \\
Drift and monitoring & 8 & 1 & 0 & 8 & 0 & 0 & 0 \\
ML validation & 8 & 4 & 1 & 4 & 0 & 2 & 0 \\
Metamorphic testing & 6 & 0 & 1 & 0 & 5 & 0 & 0 \\
Foundational oracle & 4 & 4 & 1 & 0 & 0 & 1 & 0 \\
Data contract & 2 & 2 & 0 & 0 & 0 & 0 & 0 \\
Related review & 1 & 0 & 1 & 0 & 0 & 0 & 0 \\
\bottomrule
\end{tabular}
\end{table}
\fi

%% file: sec/s05_evidence.tex
\section{Evidence by Oracle Family}
\label{sec:evidence}

\ifwithfamilies Table~\ref{tab:families} summarizes the families, and Section~S5 gives the full evidence per family, with evidence types. The cells of Table~\ref{tab:families} are our interpretation and are not findings of the cited studies.\else Table~S5 and Section~S5 give the full evidence per family, with evidence types.\fi\ Passes from different families are not independent: when several checks compare against references built from the same upstream transformation, a defect in it reaches all of them.

\ifwithfamilies
\begin{table*}[!t]
\caption{Oracle families: what a pass establishes and what it does not}
\label{tab:families}
\centering\scriptsize
\setlength{\tabcolsep}{3.5pt}
\renewcommand{\arraystretch}{1.08}
\begin{tabular}{@{}>{\raggedright\arraybackslash}p{2.1cm}>{\raggedright\arraybackslash}p{2.5cm}>{\raggedright\arraybackslash}p{2.6cm}>{\raggedright\arraybackslash}p{2.7cm}>{\raggedright\arraybackslash}p{3.2cm}>{\raggedright\arraybackslash}p{3.6cm}@{}}
\toprule
Family & Observes & A pass establishes & Does not establish & Assumptions; false-confidence mode & Studies \\
\midrule
Specified predicates, schemas, contracts & Violations of declared conditions & Structural conformance of the checked batch & Completeness or correctness of the rule suite; consumer fit & Rule encodes intent; null semantics. Type-valid but wrong values & \cite{Schelter2018Deequ,Caveness2020TFDV,Sinthong2022DQDF,Ahmetaj2025SHACL} \\
Reconciliation and migration & Counts, keys, rows across systems & Agreement under the comparison's normalization & Source correctness; shared-logic faults; agreement beyond the snapshot & Authoritative source; aligned snapshots. Matching totals read as matching content & \cite{Mekterovic2011ETL,Brkic2018Integration,Raju2024Reconciliation,Zhang2023RESTORE} \\
ETL and database testing & Outputs of declared test cases & Declared cases passed on the test data & Coverage of production variety & Representative test data. Passing suite read as validated pipeline & \cite{Homayouni2018ETL,Santos2017LoadTests,Arshad2023BigDataTesting} \\
Historical, statistical, drift & Distance to a reference window & No detectable change at the chosen power and threshold & Change below power; correctness of the window & Reference window valid. Quiet detector read as stable data & \cite{Rabanser2019Shift,Singh2026Drift,Pullu2026Joint,Shankar2022Observability} \\
Metamorphic, differential, database engine & Relations between executions or query forms & Relation held on the inputs tried & Correctness when both sides share a fault & Relation set adequate. No relation violated read as correct & \cite{Segura2016Metamorphic,Rigger2020PQS,Rigger2020NoREC,Mang2025Argus} \\
Inferred regularities and discovery & Conformity to a learned pattern or constraint & Conformity to the inferred regularity & Authority and completeness of the learned set & Sample correct and representative. Learned rule encodes sample defects & \cite{Chiang2008Rules,Song2021AutoValidate,Chen2025AutoTest,Li2022Data} \\
ML data validation & Schema and statistics against earlier data & Batch conforms to an inferred expectation & Absence of model-relevant defects & Training data was sound. Flags without impact and silent impact & \cite{Breck2019Validation,Schelter2021Jenga,Lwakatare2021Adopting,Yao2025NBTest} \\
Lineage, provenance, human review & Origin, history, a person's acceptance & Nothing about validity; a role authorized an item & Validity of traced data; adequacy of the reviewer's information & Capture complete; reviewer informed. Traceability or approval read as trust & \cite{Herschel2017Provenance,Farid2016CLAMS,Sultanum2024DataGuards} \\
\bottomrule
\end{tabular}
\end{table*}
\fi

\textbf{Specified predicates, schemas and contracts.} A pass establishes conformity of the checked batch to declared conditions, not completeness of the rule suite. For Deequ and TensorFlow Data Validation (TFDV) the material read reports no false rejection or error-rate result for a pipeline~\cite{Schelter2018Deequ,Caveness2020TFDV}. Foidl et al.\ report incorrect data types as the most frequent root cause, at 33\% of 100 issues from 11 projects~\cite{Foidl2024PipelineQuality}, so a type check addresses one cause class.

\textbf{Reconciliation and migration.} A pass establishes agreement under the chosen scope, alignment and representation. Totals lose entity assignments (C2), set equality loses multiplicity (C3) and exact agreement reproduces a shared defect (C5).

\textbf{Extract-transform-load (ETL) and database testing.} A pass establishes that declared test cases passed on the test data, not that production variety is covered; a systematic review notes that deciding actual against expected results remains difficult~\cite{Arshad2023BigDataTesting}.

\textbf{Historical, statistical and drift checks.} A pass establishes that no change was detectable at the chosen power and threshold, against a reference that inherits its history. Singh measures false-alarm rates of five detectors~\cite{Singh2026Drift}, and Pullu et al.\ report a true-positive rate of 80.4\% and a false-positive rate of 3.2\% at 137.5 million rows for one method in a strong-drift regime~\cite{Pullu2026Joint}; both are preprints.

\textbf{Metamorphic, differential and database-engine testing.} A pass establishes that a relation between executions held for the inputs tried, and a relation can hold for a faulty program~\cite{Segura2016Metamorphic}. Of the 10 records coded A4, 7 concern data processing, and the abstract of MetaCDP does not say which output properties its ten relations compare~\cite{Rehman2024MetaCDP}.

\textbf{Inferred regularities and profiling.} A profile adopted as expected behavior is a proposal. Song and He report precision of 0.961 and 0.963 and recall of 0.880 and 0.915 where a learned pattern applies (inapplicable to 429 of 1{,}000 benchmark cases), and false alarms by TFDV on more than 90\% of string columns and by Deequ on more than 20\%~\cite{Song2021AutoValidate}. A pass establishes conformity to the inferred regularity, not that future valid data will conform (C8).

\textbf{Machine-learning data validation.} A pass establishes conformity to statistics inferred from earlier data. On one binary task, 39 of 250 random corruptions were flagged by a TFDV schema although model performance stayed above the threshold~\cite{Schelter2021Jenga}.

\textbf{Lineage, provenance and human review.} Provenance supports diagnosis and snapshot alignment and establishes nothing about correctness. A human acceptance establishes that a named role accepted a rule or release, not that the person had the information the decision required.

%% file: sec/s06_witnesses.tex
\section{Oracle-Insufficiency Witnesses}
\label{sec:witnesses}

A witness is a finite constructed counterexample to ``the check passes, therefore the requirement holds''. In C1 to C6 a pass hides a violation: \texttt{NOT(amount >= 0)} returns no row for a null amount (C1); equal row counts and totals accept $\{A{:}10,B{:}20\}$ against $\{A{:}20,B{:}10\}$ (C2); set equality accepts $[A,A,B]$ against $[A,B,B]$ (C3); matching marginals accept rows $(0,1),(1,0)$ where every row must have $x=y$ (C4); candidate and reference both scale EUR by 10, not 100 (C5); and seven normalizations, from rounding to currency conversion, erase a distinction the consumer needs (C6). In C7 and C8 the check fails while the requirement holds: faithful copies are compared at different versions (C7), and a domain inferred from a sample rejects the valid value \emph{refunded} (C8). \ifwithwitnesses Table~\ref{tab:witnesses}\else Table~S6\fi\ gives the full definitions and strengthened checks.

A Python script runs 35 cases (16 witness instances, 19 controls), evaluating each requirement independently of the check; every asserted classification holds, C1 behaves the same on SQLite and DuckDB, and a second run on 6 December 2026 reproduced all 35 classifications. The witnesses show limits of inference, not frequencies, and C1 to C4 are textbook pitfalls with no documented real instance cited.

\ifwithwitnesses
\begin{table*}[!t]
\caption{Witnesses C1 to C8}
\label{tab:witnesses}
\centering\footnotesize
\setlength{\tabcolsep}{3.5pt}
\renewcommand{\arraystretch}{1.08}
\begin{tabular}{@{}>{\raggedright\arraybackslash}p{0.55cm}>{\raggedright\arraybackslash}p{3.1cm}>{\raggedright\arraybackslash}p{3.3cm}>{\raggedright\arraybackslash}p{3.7cm}>{\raggedright\arraybackslash}p{2.6cm}>{\raggedright\arraybackslash}p{2.9cm}@{}}
\toprule
Id & Requirement $R$ & Observation and rule & Witness & Missed distinction & Strengthening \\
\midrule
C1 & Every amount is present and $\ge 0$ & Rows returned by \texttt{NOT(amount >= 0)}; pass if none & One row with a null amount & Null value & \texttt{amount IS NULL OR amount < 0} \\
C2 & Balances equal per account & Row count and total; pass if both equal & $\{A{:}10,B{:}20\}$ against $\{A{:}20,B{:}10\}$ & Entity assignment & Key-aligned comparison \\
C3 & Same values with same multiplicity & Set and row count; pass if both equal & $[A,A,B]$ against $[A,B,B]$ & Multiplicity & Multiset comparison \\
C4 & Every row has $x=y$ & Marginals of $x$ and $y$ against a baseline & Rows $(0,1),(1,0)$ against $(0,0),(1,1)$ & Joint relation & Joint distribution or the relation \\
C5 & Amount follows the authorized unit rule & Candidate equals reference & Both copies scale EUR by 10, not 100 & Shared upstream error & Compare with an independent expected value \\
C6 & Equal at the consumer's precision & Equality after normalization $N$ & Seven normalizations (\ifwithcsix Table~\ref{tab:c6}\else Table~S7 of the supplement\fi) & Distinction erased by $N$ & State $N$ and the consumer equivalence \\
C7 & Target faithful to the source at the same cutoff & Equality with the current source & Event ingested between the two reads & Version difference & Align snapshot or cutoff identifier \\
C8 & Status in $\{$pending, complete, refunded$\}$ & Inferred domain from a sample & Valid value \emph{refunded} rejected & Valid unseen value & Authorized domain \\
\bottomrule
\end{tabular}
\end{table*}
\fi

\ifwithcsix
\begin{table}[!t]
\caption{C6: normalizations that pass while the requirement fails}
\label{tab:c6}
\centering\footnotesize
\begin{tabular}{@{}>{\raggedright\arraybackslash}p{2.2cm}>{\raggedright\arraybackslash}p{5.6cm}@{}}
\toprule
Normalization & Pair accepted by the check \\
\midrule
Rounding to 0.01 & 1.231 and 1.234, for a consumer needing 0.001 \\
Case folding & AB-17 and ab-17 as case-sensitive keys \\
Whitespace trim & fixed-width code with and without padding \\
Timestamp truncation & two times 23 h 59 min 58 s apart on the same day \\
Null substitution & NULL and the empty string \\
Deduplication & $[A,A,B]$ and $[A,B]$ as multisets \\
Currency conversion & 10.00 USD and 9.20 EUR at a fixed rate \\
\bottomrule
\end{tabular}
\end{table}
\fi

%% file: sec/s07_llm.tex
\section{Evaluation of Generated and Inferred Rules}
\label{sec:llm}

An inferred rule (A5) is learned from observed data; a generated rule (A6) is proposed by a model, increasingly a large language model (LLM), from text, metadata or samples. Either rule accepts the batch it came from by construction, so evidence appears only on unseen data. It then depends on two conditions: the sample behind the rule is representative ($A_\text{rep}$), and a person entitled to set the requirement has accepted the rule ($A_\text{auth}$).

\ifwithllmtab Table~\ref{tab:llm}\else Table~S8\fi\ lists seven studies, an illustrative set because the core query had no generation block: A6 records with a readable evaluation design~\cite{Gargouri2026ELT,Alexander2023LLMTests,Chen2026PrismaDV,Glock2026LeDQeR,Akella2025TabularLLM} and two learners of rules from table corpora~\cite{Song2021AutoValidate,Chen2025AutoTest}. A comparator is named in 5 of the 7, a measured count or rate of false alarms on valid data is reported in 2 (PrismaDV counts 112 false alarms on 827 clean decisions with one model against 693 for Deequ, and Song and He fold false alarms into precision), and a human evaluation or effort measure in 3. The self-citation row (Gargouri and Reza) reports 7 of 16 injected anomalies for a manual-only baseline and 16 of 16 for both an expanded manual suite and a manual-plus-LLM suite, so it cannot show whether the LLM adds anything. A generated rule evaluated on its source batch, with no comparator and no count of false rejections, supports only the statement that it is consistent with that batch.

\ifwithllmtab
\begin{table*}[!t]
\caption{Evaluation designs of seven studies that generate or infer data-validation rules. Markers: a abstract, e extraction entry, f full text; ns: not stated in the material read}
\label{tab:llm}
\centering\footnotesize
\setlength{\tabcolsep}{3.5pt}
\renewcommand{\arraystretch}{1.05}
\begin{tabular}{@{}>{\raggedright\arraybackslash}p{2.3cm}>{\raggedright\arraybackslash}p{3.7cm}>{\raggedright\arraybackslash}p{3.3cm}>{\raggedright\arraybackslash}p{4.2cm}>{\raggedright\arraybackslash}p{3.0cm}@{}}
\toprule
Study & Comparator & Evaluation data & False alarms on valid data & Human evaluation or effort \\
\midrule
Gargouri and Reza~\cite{Gargouri2026ELT} (self-citation, preprint) & Manual-only baseline; expanded manual suite; manual plus LLM\textsuperscript{a} & Three anomaly batches, 16 injected anomalies, one domain\textsuperscript{a} & ns\textsuperscript{a} & 25 LLM items audited by hand\textsuperscript{a} \\
Alexander et al.~\cite{Alexander2023LLMTests} (preprint) & Expert-written test suite\textsuperscript{e} & 96 prompt conditions, 2 models, a 9.2-million-row donations dataset\textsuperscript{e} & Not reported\textsuperscript{e} & Three human raters\textsuperscript{e} \\
Chen et al.~\cite{Chen2026PrismaDV} (PrismaDV, preprint) & Deequ, TFDV, zero- and few-shot LLM prompting, two agents, three outlier detectors\textsuperscript{f} & Two benchmarks, 60 tasks, five datasets\textsuperscript{a} & Counted: 63 clean decisions in one benchmark and 827 in the other; 112 false alarms for PrismaDV with one model and 693 for Deequ on the 827\textsuperscript{f} & Not measured\textsuperscript{f} \\
Glock et al.~\cite{Glock2026LeDQeR} (preprint) & None named\textsuperscript{a} & ``Various datasets,'' unnamed\textsuperscript{a} & ns; filters for correctness and generalizability\textsuperscript{a} & ns\textsuperscript{a} \\
Akella et al.~\cite{Akella2025TabularLLM} (preprint) & None named\textsuperscript{a} & Benchmark datasets, unnamed\textsuperscript{a} & ns\textsuperscript{a} & ns\textsuperscript{a} \\
Song and He~\cite{Song2021AutoValidate} (no LLM) & Deequ, TFDV, Potter's Wheel, XSystem, FlashProfile\textsuperscript{e} & Enterprise and government table corpora, 1,000-column benchmarks\textsuperscript{e} & Precision 0.961 and 0.963 on pattern-applicable cases, with false alarms entering precision; TFDV and Deequ false alarms on over 90\% and over 20\% of string columns\textsuperscript{e} & User study with 5 programmers, 3 succeeded\textsuperscript{e} \\
Chen et al.~\cite{Chen2025AutoTest} (Auto-Test, no LLM generation) & Sherlock, Doduo, Auto-Detect, Katara, GPT-4 variants, commercial tools\textsuperscript{e} & Two benchmarks of 1,200 columns each, 9 cleaning datasets\textsuperscript{e} & False-positive budget 0.1; benchmark rate not reported in the main text\textsuperscript{e} & None reported\textsuperscript{e} \\
\bottomrule
\end{tabular}
\end{table*}
\fi

%% file: sec/s08_implications.tex
\section{Implications and Research Agenda}
\label{sec:implications}
\label{sec:agenda}

These obligations follow from the model and the witnesses and are untested with practitioners. A pass report should name the requirement $R$ and the conditions behind the admissible class, each of which a witness shows can fail: the observation resolves the distinctions $R$ depends on ($A_\text{obs}$; C2 to C4); any reference is authoritative and independent, and any rule authorized ($A_\text{ref}$, $A_\text{auth}$; C5, C8); compared snapshots are aligned ($A_\text{snap}$; C7); null and type semantics are as intended ($A_\text{sem}$; C1); the population is stable and the sample representative ($A_\text{pop}$, $A_\text{rep}$; C8); a metamorphic relation is valid under its preconditions ($A_\text{rel}$); and normalization keeps the distinctions the consumer needs ($A_\text{norm}$; C6) (Table~\ifwithreport\ref{tab:report}\else S9\fi). A field that cannot be filled marks an assumption the check does not support. The outcomes unknown, unavailable and skipped should not be collapsed into pass, inferred and generated rules should stay proposals until a named, informed role accepts them, and evaluations should report detection and false rejection together on a unit held out from rule generation.

Open questions (Section~S9) include how often a reconciliation reference shares logic with its candidate, fault benchmarks that include valid variation, metamorphic relations on scalar, marginal or joint observations (an empty cell), snapshot semantics, and the cost of informed human authorization.

\ifwithreport
\begin{table}[!t]
\caption{Fields of a pass report and the assumption each exposes}
\label{tab:report}
\centering\footnotesize
\begin{tabular}{@{}>{\raggedright\arraybackslash}p{3.5cm}>{\raggedright\arraybackslash}p{1.6cm}>{\raggedright\arraybackslash}p{2.2cm}@{}}
\toprule
Field & Assumption & Witness \\
\midrule
Requirement identifier & $R$ & all \\
Observed quantities and their resolution & $A_\text{obs}$ & C2, C3, C4 \\
Reference identity and authority & $A_\text{ref}$, $A_\text{auth}$ & C5, C8 \\
Snapshot or cutoff identifiers & $A_\text{snap}$ & C7 \\
Null and type semantics & $A_\text{sem}$ & C1 \\
Population and sample description & $A_\text{pop}$, $A_\text{rep}$ & C8 \\
Relation and its preconditions & $A_\text{rel}$ & none \\
Normalization and equivalence & $A_\text{norm}$ & C6 \\
\bottomrule
\end{tabular}
\end{table}
\fi

%% file: sec/s09_threats.tex
\section{Threats to Validity}
\label{sec:threats}

\textbf{Search coverage.} Four of six planned sources were exported, one in part; the core query had no oracle or testing block, three query families were not run, the protocol followed the searches, and the OpenAlex check found 994 works outside the screened set. No prevalence statement is possible.

\textbf{Single-assessor screening and coding.} Each stage had one language-model assessor, verification was by a single human reviewer (the first author) with no inter-rater reliability statistic, and most of the 3{,}688 Exclude and Retain decisions had no human check, so relevant studies may be missing. One assessor coded 126 records, mostly from abstracts, and one model family graded, coded and drafted, so errors may be correlated; the matrix is provisional.

\textbf{References.} 47 of the 250 records are unverified reference strings; 11 uncited coded records are counted in the matrix (counts without them in Section~S4).

\textbf{Comparison and incidents.} Cells for two of the ten closest reviews rest on abstracts only, and the incident sources show that a pass is misread, not how often.

\textbf{Framework and witnesses.} The framework is deductive, so the corpus is described with it and does not test it.

\textbf{Authorship and tooling.} \emph{Limit:} one study discussed in detail is a preprint by two authors of this paper, and language models assisted the work (see the AI-use disclosure). \emph{Mitigation:} the study is labelled as a self-citation and is not used as evidence for the framework; the authors take responsibility for the content.

%% file: sec/s10_conclusion.tex
\section{Conclusion}
\label{sec:conclusion}

A passing validation result is an observation that a specific check, on specific data, under specific assumptions, did not detect a violation. \textbf{RQ1:} six sources of expected behavior and eight observation levels organize the approaches; specified predicates dominate the 126 coded records (67). \textbf{RQ2:} a pass establishes conformity to the chosen expectation on the observed information and supports a consumer requirement only under the assumptions listed in Section~\ref{sec:implications}. \textbf{RQ3:} detection and false rejection appear together in some studies read (PrismaDV; Song and He; Pullu et al.; Jenga), but the coded records hold 71 system papers and only 19 empirical studies. \textbf{RQ4:} of seven studies read, five name a comparator, two report measured false alarms on valid data and three report a human evaluation or effort measure. These counts are provisional. A pass should be reported with the assumptions it depends on, and evaluations should report detection and false rejection together on held-out data.

%% file: app/appendix_body.tex
\noindent The appendices reproduce the supplementary material of the article. Sections S1 to S9 give the extended related-work, method, framework, taxonomy, evidence, witness, evaluation-design, implication and research-agenda text, with the full tables (Tables S1 to S9) and figures (Figs.~S1 to S3) to which the article refers; Section~S10 lists the 250 included records. Section, table, figure and equation numbers carry the prefix S, and references to the threats-to-validity section point to Section~\ref{sec:threats} of the main text. The appendices share the bibliography of the article, which therefore includes primary studies that the main text does not cite.

\input{app/s02_related}
\input{app/s03_method}
\input{app/s04_framework}

\input{app/s05_taxonomy}
\input{app/s06_evidence}
\input{app/s07_witnesses}
\input{app/s08_llm}
\input{app/s09_implications}
\input{app/s10_agenda}

\section{Included Records}
\label{S-sec:supp:records}
Table~\ref{S-tab:records} lists the 250 records of the final set as recorded in \texttt{supplement/corpus/INCLUDE\_FINAL.csv} (title, first year recorded, grade, assigned role, and route: the database corpus or a supplementary route), sorted by grade, role and year. Bibliographic details were verified for 203 of the 250 records; the other 47 are unverified reference strings. Records that the article and this supplement cite appear in the bibliography below.

{\footnotesize
\setlength{\tabcolsep}{3pt}
\begin{longtable}{@{}r>{\raggedright\arraybackslash}p{0.45\linewidth}lc>{\raggedright\arraybackslash}p{0.17\linewidth}>{\raggedright\arraybackslash}p{0.14\linewidth}@{}}
\caption{The 250 included records}\label{S-tab:records}\\
\toprule
No. & Title & Year & Grade & Role & Route \\
\midrule
\endfirsthead
\toprule
No. & Title & Year & Grade & Role & Route \\
\midrule
\endhead
\bottomrule
\endfoot
1 & dbt Labs, Add data tests to your DAG & n/a & A & DQ-system & supplementary \\
2 & TensorFlow, Get started with TensorFlow Data Validation & n/a & A & DQ-system & supplementary \\
3 & Data quality assessment & 2002 & A & DQ-system & supplementary \\
4 & A Validation Method for Data Quality Based on Quality Grading & 2010 & A & DQ-system & database \\
5 & DATA QUALITY ASSESMENT IN DATA WAREHOUSES AND ANALYTIC TOOLS & 2013 & A & DQ-system & database \\
6 & A Methodology and Architecture Embedding Quality Assessment in Data Integration & 2014 & A & DQ-system & database \\
7 & DQ2S – A framework for data quality-aware information management & 2015 & A & DQ-system & database \\
8 & Evaluating the Quality of Social Media Data in Big Data Architecture & 2015 & A & DQ-system & database \\
9 & A framework for ensuring the quality of a big data service & 2016 & A & DQ-system & supplementary \\
10 & CLAMS: Bringing Quality to Data Lakes & 2016 & A & DQ-system & supplementary \\
11 & Big Data Validation Case Study & 2017 & A & DQ-system & database \\
12 & Executable Data Quality Models & 2017 & A & DQ-system & database \\
13 & QDflows: A System Driven by Knowledge Bases for Designing Quality-Aware Data flows & 2017 & A & DQ-system & database \\
14 & The Data Linter: Lightweight Automated Sanity Checking for ML Data Sets & 2017 & A & DQ-system & supplementary \\
15 & Automating large-scale data quality verification & 2018 & A & DQ-system & supplementary \\
16 & Data quality: The role of empiricism & 2018 & A & DQ-system & supplementary \\
17 & Data Validation for Machine Learning & 2019 & A & DQ-system & supplementary \\
18 & Diagnosing Data Pipeline Failures Using Action Languages & 2019 & A & DQ-system & supplementary \\
19 & Differential Data Quality Verification on Partitioned Data & 2019 & A & DQ-system & supplementary \\
20 & DQA: Scalable, Automated and Interactive Data Quality Advisor & 2019 & A & DQ-system & database \\
21 & Unit testing data with Deequ & 2019 & A & DQ-system & supplementary \\
22 & An Alternative View on Data Processing Pipelines from the DOLAP 2019 Perspective & 2020 & A & DQ-system & database \\
23 & Data Pipeline Management in Practice: Challenges and Opportunities & 2020 & A & DQ-system & supplementary \\
24 & pandera: Statistical Data Validation of Pandas Dataframes & 2020 & A & DQ-system & supplementary \\
25 & TensorFlow Data Validation: Data Analysis and Validation in Continuous ML Pipelines & 2020 & A & DQ-system & supplementary \\
26 & Towards Automated Detection of Data Pipeline Faults & 2020 & A & DQ-system & database \\
27 & Automated data validation in machine learning systems & 2021 & A & DQ-system & supplementary \\
28 & DaQL 2.0: Measure Data Quality based on Entity Models & 2021 & A & DQ-system & database \\
29 & DuckDQ: Data Quality Assertions for Machine Learning Pipelines & 2021 & A & DQ-system & supplementary \\
30 & On the experiences of adopting automated data validation in an industrial machine learning project & 2021 & A & DQ-system & supplementary \\
31 & On the Trade-off Between Robustness and Complexity in Data Pipelines & 2021 & A & DQ-system & database \\
32 & SparkDQ: Efficient generic big data quality management on distributed data-parallel computation & 2021 & A & DQ-system & database \\
33 & A Data Quality Framework for Graph-Based Virtual Data Integration Systems & 2022 & A & DQ-system & database \\
34 & Data Smells in Public Datasets & 2022 & A & DQ-system & supplementary \\
35 & DQDF: Data-Quality-Aware Dataframes & 2022 & A & DQ-system & supplementary \\
36 & Formal Approach to Data Accuracy Evaluation & 2022 & A & DQ-system & database \\
37 & Preliminary Findings on the Occurrence and Causes of Data Smells in a Real-World Business Travel Data Processing Pipeline & 2022 & A & DQ-system & database \\
38 & An assurance process for Big Data trustworthiness & 2023 & A & DQ-system & database \\
39 & Automated data validation: An industrial experience report & 2023 & A & DQ-system & database \\
40 & DQSOps: Data Quality Scoring Operations Framework for Data-Driven Applications & 2023 & A & DQ-system & supplementary \\
41 & Identifying and managing data quality requirements: a design science study in the field of automated driving & 2023 & A & DQ-system & database \\
42 & PyDaQu: Python Data Quality Code Generation Based on Data Architecture & 2023 & A & DQ-system & database \\
43 & ydata-profiling: Accelerating data-centric AI with high-quality data & 2023 & A & DQ-system & database \\
44 & A design theory for data quality tools in data ecosystems: Findings from three industry cases & 2024 & A & DQ-system & database \\
45 & A Theoretical Framework for AI-driven data quality monitoring in high-volume data environments & 2024 & A & DQ-system & supplementary \\
46 & BIGOWL4DQ: Ontology-driven approach for Big Data quality meta-modelling, selection and reasoning & 2024 & A & DQ-system & database \\
47 & Data Guards: Challenges and Solutions for Fostering Trust in Data & 2024 & A & DQ-system & database \\
48 & Data Validation using Great Expectations & 2024 & A & DQ-system & database \\
49 & A Framework for Data Quality and Protection Management in Service-Based Data Pipelines & 2025 & A & DQ-system & database \\
50 & Addressing Data Quality and Consistency Issues in Cloud-Based Big Data Environments & 2025 & A & DQ-system & database \\
51 & Data Profiling for Data Quality Assessment: A First Oncoming Methodological Proposal & 2025 & A & DQ-system & database \\
52 & Data Smells Are Sneaky & 2025 & A & DQ-system & supplementary \\
53 & Establishing Trust in AI-Driven Data Observability and Quality Control: A Framework for Reliable and Scalable Standards & 2025 & A & DQ-system & database \\
54 & Immune-Inspired, Statistically-Validated Anomaly Detection for Data Quality Assurance in Large-Scale Data Engineering & 2025 & A & DQ-system & database \\
55 & Maximizing data quality while ensuring data protection in service-based data pipelines & 2025 & A & DQ-system & database \\
56 & Operationalizing and Automating Data Validation in Data Spaces & 2025 & A & DQ-system & database \\
57 & Real-Time Data Validation and Notification System for MySQL using Shell Scripting and Zapier Automation & 2025 & A & DQ-system & database \\
58 & AI Driven Data Validation and Compliance Framework for Real-Time Cloud Pipelines & 2026 & A & DQ-system & database \\
59 & AI-Based Automated Data Quality Management System for Noise Detection in Numerical Data Pipelines & 2026 & A & DQ-system & database \\
60 & AI-Driven Data Quality Monitoring for Enterprise Cloud Data Platforms & 2026 & A & DQ-system & database \\
61 & Anomaly detection in data warehouse using machine learning techniques & 2026 & A & DQ-system & database \\
62 & Data Quality Enhancement Techniques in Big Data Pipelines & 2026 & A & DQ-system & database \\
63 & Designing a Framework for DataOps: Improving Data Quality and Pipeline Efficiency in Data Science & 2026 & A & DQ-system & database \\
64 & Evaluating Data Quality Tools: Measurement Capabilities and LLM Integration & 2026 & A & DQ-system & supplementary \\
65 & Quantifying and Controlling Defect Amplification in Multi-Stage ELT Pipelines Using Directed Acyclic Transformation Models & 2026 & A & DQ-system & database \\
66 & Trustworthy DataOps for the Medallion Lakehouse & 2026 & A & DQ-system & database \\
67 & Utilizing ER Model Extraction for an Industry Data Validation Use Case & 2026 & A & DQ-system & database \\
68 & Testing ETL / data warehouse: Homayouni thesis (Colorado State University) listed at mountainscholar & n/a & A & ETL-testing & supplementary \\
69 & ETLDiff: A Semi-Automatic Framework for Regression Test of ETL Software & 2006 & A & ETL-testing & supplementary \\
70 & A Comprehensive Approach to Data Warehouse Testing & 2009 & A & ETL-testing & supplementary \\
71 & A Generic Procedure for Integration Testing of ETL Procedures & 2011 & A & ETL-testing & database \\
72 & Data warehouse testing: A prototype-based methodology & 2011 & A & ETL-testing & database \\
73 & New ideas track: Testing MapReduce-style programs & 2011 & A & ETL-testing & supplementary \\
74 & Testing \& quality assurance in data migration projects & 2011 & A & ETL-testing & database \\
75 & Big data: Testing approach to overcome quality challenges & 2013 & A & ETL-testing & supplementary \\
76 & Efficient mutation analysis of relational database structure using mutant schemata and parallelisation & 2013 & A & ETL-testing & supplementary \\
77 & A scalable big data test framework & 2015 & A & ETL-testing & supplementary \\
78 & Big data transformation testing based on data reverse engineering & 2015 & A & ETL-testing & supplementary \\
79 & Testing data transformations in MapReduce programs & 2015 & A & ETL-testing & supplementary \\
80 & Applying combinatorial test data generation to big data applications & 2016 & A & ETL-testing & supplementary \\
81 & Automated data validation for data warehouse testing & 2016 & A & ETL-testing & database \\
82 & Big data validation and quality assurance - issues, challenges, and needs & 2016 & A & ETL-testing & supplementary \\
83 & Extending search-based software testing techniques to big data applications & 2016 & A & ETL-testing & supplementary \\
84 & Generalized Big Data Test Framework for ETL migration & 2016 & A & ETL-testing & database \\
85 & Quality assurance for big data application: Issues, challenges, and needs & 2016 & A & ETL-testing & supplementary \\
86 & Data generator for evaluating ETL process quality & 2017 & A & ETL-testing & database \\
87 & Experiences in testing and analysing data intensive systems & 2017 & A & ETL-testing & supplementary \\
88 & Experimental Evaluation of Automatic Tests Cases in Data Analytics Applications Loading Procedures & 2017 & A & ETL-testing & database \\
89 & Towards ex vivo testing of MapReduce applications & 2017 & A & ETL-testing & supplementary \\
90 & A method-level test generation framework for debugging big data applications & 2018 & A & ETL-testing & supplementary \\
91 & A Time-Constrained Algorithm for Integration Testing in a Data Warehouse Environment & 2018 & A & ETL-testing & database \\
92 & Automatic testing of design faults in MapReduce applications & 2018 & A & ETL-testing & supplementary \\
93 & Early integration testing for entity reconciliation in the context of heterogeneous data sources & 2018 & A & ETL-testing & supplementary \\
94 & Property-Based Testing for Spark Streaming & 2018 & A & ETL-testing & supplementary \\
95 & Testing Extract-Transform-Load Process in Data Warehouse Systems & 2018 & A & ETL-testing & database \\
96 & Data quality in ETL process: A preliminary study & 2019 & A & ETL-testing & database \\
97 & Data Validation in ETL Using TALEND & 2019 & A & ETL-testing & database \\
98 & On Testing Data-Intensive Software Systems & 2019 & A & ETL-testing & supplementary \\
99 & BigTest: A Symbolic Execution Based Systematic Test Generation Tool for Apache Spark & 2020 & A & ETL-testing & supplementary \\
100 & Automatic Data Validation and Testing for Enterprise Asset Management in the Power and Utilities industry & 2021 & A & ETL-testing & database \\
101 & Data Validation and Migration-A Theoretical Perspective & 2021 & A & ETL-testing & database \\
102 & Efficient Fuzz Testing for Apache Spark Using Framework Abstraction (BigFuzz) & 2021 & A & ETL-testing & supplementary \\
103 & Cloud Computing based Data Validation and Migration in ETL using Talend & 2022 & A & ETL-testing & database \\
104 & Data Validation Testing & 2022 & A & ETL-testing & database \\
105 & Co-Dependence Aware Fuzzing for Dataflow-based Big Data Analytics (CoFuzz) & 2023 & A & ETL-testing & supplementary \\
106 & Veer: Verifying Equivalence of Dataflow Versions in Iterative Data Analytics (Extended Version) & 2023 & A & ETL-testing & supplementary \\
107 & Comprehensive Functional ETL Testing Methodologies for Real-World Data & 2024 & A & ETL-testing & database \\
108 & Ensuring Data Integrity: A Strategic Approach to Reconciliation in Data Migration Projects & 2024 & A & ETL-testing & database \\
109 & Ensuring Data Integrity in Multi-Tenant Cloud Environments Through Advanced Testing & 2025 & A & ETL-testing & database \\
110 & A Multi-Layer Testing Framework for Automated Data Quality Assurance in Cloud-Native ELT Pipelines & 2026 & A & ETL-testing & supplementary \\
111 & Operationalizing Property-Based Testing for Data-Intensive Scalable Computing Systems (arXiv listing also shows title "Properties with Holes: Meta-Property-Based Testing of Data-Intensive Computing Frameworks") & 2026 & A & ETL-testing & supplementary \\
112 & TOGA: A Neural Method for Test Oracle Generation & 2022 & A & LLM-generation & supplementary \\
113 & Evaluating the Decency and Consistency of Data Validation Tests Generated by LLMs & 2023 & A & LLM-generation & supplementary \\
114 & Automated Discovery of Test Oracles for Database Management Systems Using LLMs (Argus) & 2025 & A & LLM-generation & supplementary \\
115 & Quality Assessment of Tabular Data using Large Language Models and Code Generation & 2025 & A & LLM-generation & supplementary \\
116 & Agentic Proof and Property-Based Testing via Property-Templates in Data-Intensive Computing & 2026 & A & LLM-generation & supplementary \\
117 & Data Quality Rule Generation with LLMs & 2026 & A & LLM-generation & supplementary \\
118 & Empirical evaluation of LLMs capabilities for data pipeline generation on Databricks platform & 2026 & A & LLM-generation & database \\
119 & Lineage-Aware Semantic Validation and Verified Self-Repair for Reliable Data Pipelines & 2026 & A & LLM-generation & database \\
120 & PrismaDV: Automated Task-Aware Data Unit Test Generation & 2026 & A & LLM-generation & supplementary \\
121 & Scalable Autogen Multi-Agent Framework for Data Quality Validation Using Azure Open AI & 2026 & A & LLM-generation & database \\
122 & The ML Test Score: A Rubric for ML Production Readiness and Technical Debt Reduction & 2017 & A & ML-validation & supplementary \\
123 & Risk-Based Data Validation in Machine Learning-Based Software Systems & 2019 & A & ML-validation & database \\
124 & JENGA - A Framework to Study the Impact of Data Errors on the Predictions of Machine Learning Models & 2021 & A & ML-validation & supplementary \\
125 & Lightweight Inspection of Data Preprocessing in Native Machine Learning Pipelines & 2021 & A & ML-validation & supplementary \\
126 & A monitoring framework for deployed machine learning models with supply chain examples & 2022 & A & ML-validation & supplementary \\
127 & Data distribution debugging in machine learning pipelines & 2022 & A & ML-validation & supplementary \\
128 & Data management for production quality deep learning models: Challenges and solutions & 2022 & A & ML-validation & database \\
129 & Towards Observability for Production Machine Learning Pipelines [Vision] & 2022 & A & ML-validation & supplementary \\
130 & A Regression Testing Framework with Automated Assertion Generation for Machine Learning Notebooks & 2025 & A & ML-validation & supplementary \\
131 & An Architecture for Model Monitoring System with Automated Data Validation and Failure Handling & 2025 & A & ML-validation & database \\
132 & Monitoring and Observability of Machine Learning Systems: Current Practices and Gaps & 2025 & A & ML-validation & supplementary \\
133 & Stress-Testing ML Pipelines with Adversarial Data Corruption & 2025 & A & ML-validation & database \\
134 & CTML: A Comprehensive Framework for Continuous Testing in Machine Learning Operations & 2026 & A & ML-validation & supplementary \\
135 & From diagnosis to repair: A model-driven framework for root cause analysis of machine learning pipelines & 2026 & A & ML-validation & database \\
136 & Statistically testing training data for unwanted error patterns using rule-oriented regression & 2026 & A & ML-validation & database \\
137 & Unsupervised, robust, and lightweight detection of data pattern anomalies and outliers & 2026 & A & ML-validation & database \\
138 & Dynamically discovering likely program invariants to support program evolution & 2001 & A & constraint-inference & supplementary \\
139 & Mining database structure; or, how to build a data quality browser & 2002 & A & constraint-inference & supplementary \\
140 & Conditional functional dependencies for data cleaning & 2007 & A & constraint-inference & supplementary \\
141 & Discovering Data Quality Rules & 2008 & A & constraint-inference & supplementary \\
142 & Data Validation with OWL Integrity Constraints & 2010 & A & constraint-inference & database \\
143 & Data Quality through Model Checking Techniques & 2011 & A & constraint-inference & database \\
144 & Discovering Denial Constraints & 2013 & A & constraint-inference & supplementary \\
145 & Are My Invariants Valid? A Learning Approach & 2019 & A & constraint-inference & supplementary \\
146 & SCODED: Statistical Constraint Oriented Data Error Detection & 2020 & A & constraint-inference & supplementary \\
147 & Auto-Validate: Unsupervised Data Validation Using Data-Domain Patterns Inferred from Data Lakes & 2021 & A & constraint-inference & supplementary \\
148 & DMN4DQ: When data quality meets DMN & 2021 & A & constraint-inference & database \\
149 & Ensuring Data Readiness for Quality Requirements with Help from Procedure Reuse & 2021 & A & constraint-inference & database \\
150 & PALADIN: A process-based constraint language for data validation & 2024 & A & constraint-inference & database \\
151 & Auto-Test: Learning Semantic-Domain Constraints for Unsupervised Error Detection in Tables & 2025 & A & constraint-inference & supplementary \\
152 & Common Foundations for SHACL, ShEx, and PG-Schema & 2025 & A & constraint-inference & database \\
153 & Validation Without Rules: A Data Integration Case Study & 2025 & A & constraint-inference & database \\
154 & Data Contracts: Implementation and Validation (thesis, DORIA) & n/a & A & data-contract & supplementary \\
155 & Driving Data Quality with Data Contracts: A comprehensive guide to building reliable, trusted, and effective data platforms & 2023 & A & data-contract & database \\
156 & Failing Loudly: An Empirical Study of Methods for Detecting Dataset Shift & 2019 & A & drift & supplementary \\
157 & Detecting drifts in data streams using Kullback-Leibler (KL) divergence measure for data engineering applications & 2024 & A & drift & database \\
158 & Open-Source Drift Detection Tools in Action: Insights from Two Use Cases & 2024 & A & drift & supplementary \\
159 & A framework for the predictive monitoring and data quality assurance in the cloud continuum & 2026 & A & drift & database \\
160 & An Adaptive Intelligent Self-Aware Framework for Optimized and Self-Adaptive Data Engineering Pipelines & 2026 & A & drift & database \\
161 & Beyond Marginal Monitoring: Distributed Joint-Distribution Testing for Data Concept Drift in Large Scale E-Commerce Operations & 2026 & A & drift & supplementary \\
162 & End-to-end data quality-driven framework for machine learning in production environment & 2026 & A & drift & database \\
163 & When Drift Detectors Cry Wolf: False Alarm Rates in Continuous ML Monitoring & 2026 & A & drift & supplementary \\
164 & On Testing Non-Testable Programs & 1982 & A & foundational-oracle & supplementary \\
165 & A Mathematical Framework for the Investigation of Testing & 1983 & A & foundational-oracle & supplementary \\
166 & PIE: A dynamic failure-based technique & 1992 & A & foundational-oracle & supplementary \\
167 & QuickCheck: A Lightweight Tool for Random Testing of Haskell Programs & 2000 & A & foundational-oracle & supplementary \\
168 & Designing and comparing automated test oracles for GUI-based software applications & 2007 & A & foundational-oracle & supplementary \\
169 & Programs, Tests, and Oracles: The Foundations of Testing Revisited & 2011 & A & foundational-oracle & supplementary \\
170 & Test oracle assessment and improvement & 2016 & A & foundational-oracle & supplementary \\
171 & Provenance in Databases: Why, How, and Where & 2009 & A & lineage & supplementary \\
172 & Improving Business Intelligence Traceability and Accountability: An Integrated Framework of BI Product and Metacontent Map & 2014 & A & lineage & database \\
173 & HYPNOS: Interactive Data Lineage Tracing for Data Transformation Scripts & 2025 & A & lineage & database \\
174 & Massive Stochastic Testing of SQL & 1998 & A & metamorphic & supplementary \\
175 & Mutating database queries & 2007 & A & metamorphic & supplementary \\
176 & Detecting Optimization Bugs in Database Engines via Non-Optimizing Reference Engine Construction & 2020 & A & metamorphic & supplementary \\
177 & Finding Bugs in Database Systems via Query Partitioning & 2020 & A & metamorphic & supplementary \\
178 & Testing Database Engines via Pivoted Query Synthesis & 2020 & A & metamorphic & supplementary \\
179 & Towards a Complete Metamorphic Testing Pipeline & 2023 & A & metamorphic & supplementary \\
180 & MetaCDP: Metamorphic Testing for Quality Assurance of Containerized Data Pipelines & 2024 & A & metamorphic & supplementary \\
181 & Delta Debugging in the Absence of Test Oracles Through Metamorphic Testing & 2026 & A & metamorphic & supplementary \\
182 & Metamorphic Testing in the Age of LLMs & 2026 & A & metamorphic & supplementary \\
183 & Testing MapReduce programs: A mapping study & 2013 & A & related-review & supplementary \\
184 & Profiling relational data: a survey & 2015 & A & related-review & supplementary \\
185 & The Oracle Problem in Software Testing: A Survey & 2015 & A & related-review & supplementary \\
186 & A Survey on Metamorphic Testing & 2016 & A & related-review & supplementary \\
187 & A survey on quality assurance techniques for big data applications & 2017 & A & related-review & supplementary \\
188 & Data Lifecycle Challenges in Production Machine Learning: A Survey & 2018 & A & related-review & supplementary \\
189 & Metamorphic Testing: A Review of Challenges and Opportunities & 2018 & A & related-review & supplementary \\
190 & Chapter Five - Data Warehouse Testing & 2019 & A & related-review & database \\
191 & Exploring the specificities and challenges of testing big data systems & 2019 & A & related-review & supplementary \\
192 & Testing MapReduce programs: A systematic mapping study & 2019 & A & related-review & supplementary \\
193 & A preliminary overview of the situation in big data testing & 2021 & A & related-review & supplementary \\
194 & A Review on Oracle Issues in Machine Learning & 2021 & A & related-review & supplementary \\
195 & A Survey of Data Quality Measurement and Monitoring Tools & 2022 & A & related-review & supplementary \\
196 & Big Data Testing Techniques: Taxonomy, Challenges and Future Trends & 2022 & A & related-review & database \\
197 & A Grey Literature Review on Data Stream Processing applications testing & 2023 & A & related-review & database \\
198 & A Survey of Data Quality Requirements That Matter in ML Development Pipelines & 2023 & A & related-review & supplementary \\
199 & A survey of open-source data quality tools & 2024 & A & related-review & supplementary \\
200 & Data pipeline quality: Influencing factors, root causes of data-related issues, and processing problem areas for developers & 2024 & A & related-review & database \\
201 & A Catalog of Data Errors & 2026 & A & related-review & supplementary \\
202 & Managing Data Quality for a Drug Safety Surveillance System & 2013 & B & case-evidence & database \\
203 & Validating the extract, transform, load process used to populate a large clinical research database & 2016 & B & case-evidence & database \\
204 & Assessing Quality of Real-World Data Supplied by an Automated Surgical Data Pipeline & 2019 & B & case-evidence & database \\
205 & Clinical Information Model Based Data Quality Checks:Theory and Example & 2019 & B & case-evidence & database \\
206 & Initializing a hospital-wide data quality program. The AP-HP experience. & 2019 & B & case-evidence & database \\
207 & Improving Data Quality in Medical Research: A Monitoring Architecture for Clinical and Translational Data Warehouses & 2020 & B & case-evidence & database \\
208 & Data Quality Check in Cancer Imaging Research: Deploying and Evaluating the DIQCT Tool & 2022 & B & case-evidence & database \\
209 & Automating Electronic Health Record Data Quality Assessment & 2023 & B & case-evidence & database \\
210 & Data pipelines in a public health emergency: The human in the machine & 2023 & B & case-evidence & database \\
211 & Implementing Automated Data Validation for Canadian Political Datasets & 2023 & B & case-evidence & supplementary \\
212 & System for automated Quality Control (SaQC) to enable traceable and reproducible data streams in environmental science & 2023 & B & case-evidence & database \\
213 & 'Where have my patients gone?': A simulation study on real-world data processing in Clinical Data Warehouses & 2024 & B & case-evidence & database \\
214 & Reliable Data Serving for Data-Driven Decision-Making in Radio Networks: A Data-Centric Approach to Stream Quality Validation & 2025 & B & case-evidence & database \\
215 & "Detective Work We Shouldn't Have to Do": Practitioner Challenges in Regulatory-Aligned Data Quality in Machine Learning Systems & 2026 & B & case-evidence & supplementary \\
216 & A generative approach for semantic auditing of electronic health records & 2026 & B & case-evidence & database \\
217 & A generative artificial intelligence framework for automated data quality rule generation in power grid systems & 2026 & B & case-evidence & database \\
218 & Towards a Modular Testing Environment for Digital Battery Passports & 2026 & B & case-evidence & database \\
219 & A survey of data quality tools & 2005 & B & related-review & supplementary \\
220 & Methodologies for data quality assessment and improvement & 2009 & B & related-review & supplementary \\
221 & An overview of open source data quality tools & 2010 & B & related-review & supplementary \\
222 & Foundations of Data Quality Management & 2012 & B & related-review & supplementary \\
223 & Heterogeneous data-integration and data quality: Overview of conflicts & 2012 & B & related-review & database \\
224 & A Survey on Concept Drift Adaptation & 2014 & B & related-review & supplementary \\
225 & Data quality issues in big data & 2015 & B & related-review & database \\
226 & The challenges of data quality and data quality assessment in the big data era & 2015 & B & related-review & supplementary \\
227 & Big data and quality: A literature review & 2016 & B & related-review & supplementary \\
228 & Relaxed Functional Dependencies - A Survey of Approaches & 2016 & B & related-review & supplementary \\
229 & A survey on provenance: What for? What form? What from? & 2017 & B & related-review & supplementary \\
230 & Testing Scientific Software: A Systematic Literature Review & 2018 & B & related-review & supplementary \\
231 & Learning under Concept Drift: A Review & 2019 & B & related-review & supplementary \\
232 & Machine Learning Testing: Survey, Landscapes and Horizons & 2019 & B & related-review & supplementary \\
233 & On testing machine learning programs & 2020 & B & related-review & database \\
234 & Dimensions of Automated ETL Management: A Contemporary Literature Review & 2022 & B & related-review & database \\
235 & Improving Data Quality in Clinical Research Informatics Tools & 2022 & B & related-review & database \\
236 & A Systematic Review of Data Quality in CPS and IoT for Industry 4.0 & 2023 & B & related-review & supplementary \\
237 & Context-aware Big Data Quality Assessment: A Scoping Review & 2023 & B & related-review & database \\
238 & Data collection and quality challenges in deep learning: a data-centric AI perspective & 2023 & B & related-review & supplementary \\
239 & Software Testing with Large Language Models: Survey, Landscape, and Vision & 2023 & B & related-review & supplementary \\
240 & A review of data-quality dimensions for big data & 2024 & B & related-review & supplementary \\
241 & A survey of pipeline tools for data engineering & 2024 & B & related-review & supplementary \\
242 & A Survey on Data Quality Dimensions and Tools for Machine Learning Invited Paper & 2024 & B & related-review & database \\
243 & Quality assurance strategies for machine learning applications in big data analytics: an overview & 2024 & B & related-review & database \\
244 & Use of Metadata-Driven Approaches for Data Harmonization in the Medical Domain: Scoping Review & 2024 & B & related-review & database \\
245 & A Comprehensive Review of AI and ML in Data Governance and Data Quality & 2025 & B & related-review & database \\
246 & Data quality assessment in healthcare, dimensions, methods and tools: a systematic review & 2025 & B & related-review & database \\
247 & Large Language Models and Data Quality for Knowledge Graphs & 2025 & B & related-review & database \\
248 & Unfolding Data Quality Dimensions in Practice: A Survey & 2025 & B & related-review & supplementary \\
249 & Quality matters: A decadal systematic exploration of data quality in IoT environment & 2026 & B & related-review & database \\
250 & Semantic constraint validation in knowledge representation for the semantic web: A survey, taxonomy and research challenges & 2026 & B & related-review & database \\
\end{longtable}}

%% file: app/s02_related.tex
\section{Related Surveys and Background}
\label{S-sec:related}

\subsection{Related Secondary Studies}
\label{S-sec:related:surveys}

The final set holds 51 secondary studies (19 graded A and 32 graded B). Table~\ref{S-tab:reviews} lists the 10 that we judged closest in scope, meaning that they review validation, testing or quality assessment of pipeline data or the oracle problem. The selection has no formal criterion. Each row records the unit of analysis and the difference from the unit used here, on the basis of the abstract or extraction entry read; counts such as 119 primary studies are those reported there, and the table makes no judgment about review quality.

\begin{table*}[!t]
\caption{Closest secondary studies and the unit of analysis of each}
\label{S-tab:reviews}
\centering\scriptsize
\renewcommand{\arraystretch}{1.08}
\begin{tabular}{@{}>{\raggedright\arraybackslash\hspace{0pt}}p{0.135\linewidth}>{\raggedright\arraybackslash\hspace{0pt}}p{0.219\linewidth}>{\raggedright\arraybackslash\hspace{0pt}}p{0.161\linewidth}>{\raggedright\arraybackslash\hspace{0pt}}p{0.333\linewidth}@{}}
\toprule
Study & Scope and method & Unit of analysis & Difference from this review \\
\midrule
Barr et al.~\cite{Barr2015Oracle} & Oracle problem; 694 publications classified & Oracle approach & Software under test; versioned pipeline data, reconciliation and release policy are outside scope \\
Segura et al.~\cite{Segura2016Metamorphic} & Metamorphic testing; 119 primary studies & Metamorphic relation & Cross-execution relations are not compared with other expectation sources \\
Ehrlinger and W\"o\ss~\cite{Ehrlinger2022Tools} & Data quality measurement tools; 13 tools evaluated in detail & Tool capability & Capabilities are compared; the claim supported by a pass is not \\
Papastergios et al., 2024~\cite{Papastergios2024OpenSource} & Open-source data quality tools; 6 tools & Tool function by dimension & Practical mapping of functions to dimensions \\
Papastergios et al., 2025~\cite{Papastergios2025Dimensions} & Data quality dimensions in practice; 7 tools & Tool function by dimension & Same line of work with a larger tool set and a dimension focus \\
Priestley et al.~\cite{Priestley2023Requirements} & Data quality requirements in machine learning (ML) pipelines & Requirement per pipeline stage & Requirements are organized; methods and pass semantics are not \\
Foidl et al.~\cite{Foidl2024PipelineQuality} & Multivocal review and mined issue data (100 issues, 11 projects) & Influencing factor, issue cause & Causes of problems, not accepted results \\
Arshad et al.~\cite{Arshad2023BigDataTesting} & Big-data testing; systematic review of 2010 to 2021 & Technique by processing phase & Techniques and phases; expected-behavior source is not the organizing unit \\
Homayouni~\cite{Homayouni2019DWTesting} & Data-warehouse testing chapter & Testing technique & Classification of techniques and open problems \\
Rehberger et al.~\cite{Rehberger2026Tools} & Six tools compared from documentation (short paper) & Tool capability & Documented capability is not measured detection \\
\bottomrule
\end{tabular}
\end{table*}

The two tool surveys of Papastergios and colleagues are versions of one line of work, as recorded in the pilot extraction. The 2024 report covers six open-source tools~\cite{Papastergios2024OpenSource}, and the 2025 report covers seven and is organized around data quality dimensions in practice~\cite{Papastergios2025Dimensions}. Both are cited and counted as two rows of Table~\ref{S-tab:reviews}. Other reviews are domain-bound or lie further from pipeline validation and cover healthcare data quality assessment~\cite{Hosseinzadeh2025Data}, cyber-physical systems and the Internet of Things~\cite{Goknil2023CPS}, context-aware big data quality~\cite{Fadlallah2023Context} and quality dimensions and tools for machine learning~\cite{Zhou2024DQTools}. A survey of semantic constraint validation concerns the consistency of a knowledge model and not of pipeline output~\cite{Ferreirone2026Semantic}.

The 10 rows of Table~\ref{S-tab:reviews} use the following units of analysis: the oracle approach (1), the relation (1), the tool or tool function (4), the requirement (1), the cause or factor (1) and the technique (2). In the abstracts and extraction entries read for these 10, none organizes validation methods by the source and authority of expected behavior, the information observed and the assumptions under which a pass supports a stated requirement. The 19 reviews graded A were not re-checked in full text, and the other 41 secondary studies are outside the table, so this is a difference of unit among the 10 reviews read and not a claim that no other review does this.

\subsection{Background Concepts}
\label{S-sec:related:background}

Data quality is conventionally described by dimensions. Wang and Strong tied the notion to the data consumer~\cite{Wang1996Beyond}, Batini et al.\ compared assessment and improvement methodologies~\cite{Batini2009Methodologies}, and Fan and Geerts supply formal foundations for dependencies and cleaning~\cite{Fan2012Foundations}. Dimensions name what may be measured. They do not say what a passing measurement establishes, which depends on what the measurement observes and on the requirement it is read against.

Software testing supplies the oracle vocabulary used here (Section~\ref{S-sec:framework:barr}) and a body of transferable techniques. Metamorphic testing can replace a missing correct output with a relation between executions~\cite{Chen2018Metamorphic,Segura2016Metamorphic}. Database management system (DBMS) testing builds oracles without a reference engine~\cite{Rigger2020PQS,Rigger2020TLP,Rigger2020NoREC}; these target engine defects, and Section~\ref{S-sec:evidence:meta} discusses what transfers. Reviews of machine-learning testing and of oracle issues in machine learning extend the oracle discussion to learned components~\cite{Zhang2019MLTesting,Seca2021OracleML}.

%% file: app/s03_method.tex
\section{Review Methodology}
\label{S-sec:method}

\begin{figure*}[!t]
\centering
\includegraphics[width=\textwidth]{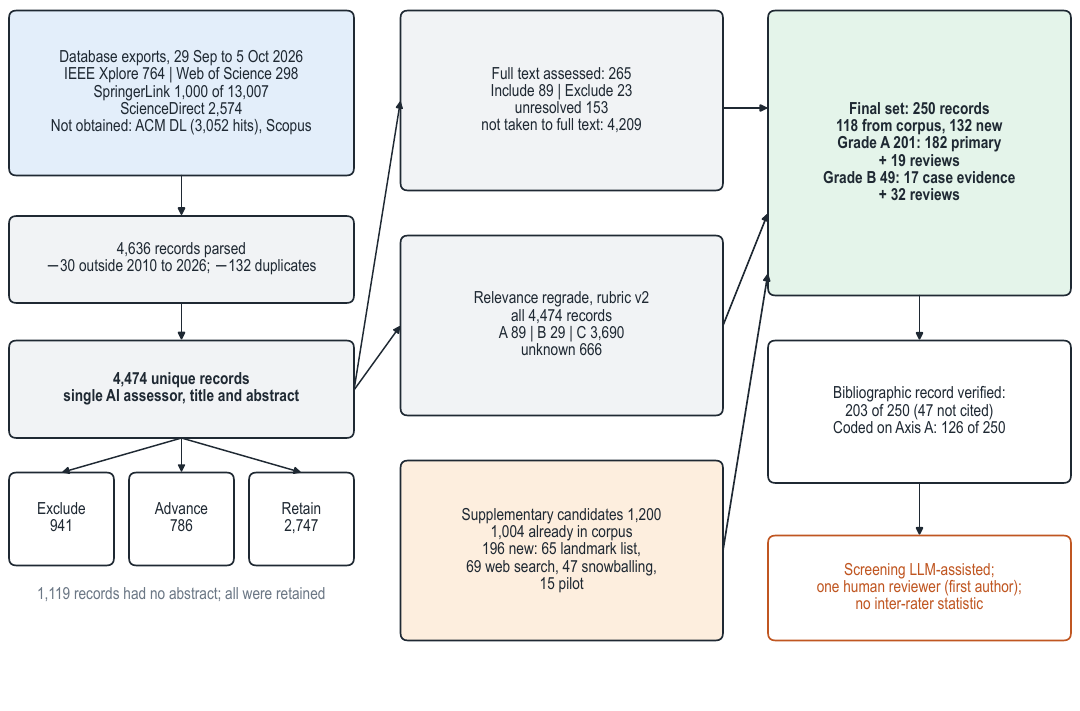}
\caption{Study flow with counts from the screening and grading records. Raw counts of the four exported sources are interface counts. The 250 records of the final set include 118 from the database corpus and 132 from supplementary routes.}
\label{S-fig:flow}
\end{figure*}

All counts in this section come from the screening and grading records deposited with the article. Fig.~\ref{S-fig:flow} summarizes the flow.

\subsection{Design, Label and Reporting}
\label{S-sec:method:design}

The study is a structured critical review. It maps validation approaches and evaluates what their accepted results warrant; it does not pool effects. The design draws on guidance for scoping reviews~\cite{Arksey2005Scoping,Peters2020Scoping}, the PRISMA-ScR reporting items~\cite{Tricco2018PRISMAScR}, mapping and literature-review guidelines for software engineering~\cite{Petersen2015Guidelines,Kitchenham2007Guidelines}, multivocal guidance~\cite{Garousi2019MLR} and snowballing~\cite{Wohlin2014Snowballing}. It does not claim compliance with PRISMA-ScR or PRISMA 2020~\cite{Page2021PRISMA}. Following the typology of Grant and Booth~\cite{Grant2009Typology}, the study is labelled a critical review, and the scoping-style mapping is its evidence base.

The protocol was written after the database searches had been run: the exports date from 29 September to 5 October 2026, and protocol version 0.4 is dated 13 October 2026. It was drafted for two independent human reviewers and, after a 30-record calibration (whose outcome is not recorded in the logs used here), amended to single-assessor screening by a language model. The protocol is therefore retrospective and was not registered. Departures from the plan and their consequences are tabulated in the supplement and discussed in the threats-to-validity section of the main article.

\subsection{Information Sources and Search}
\label{S-sec:method:search}

The core query combined three concept blocks: (``data quality'' OR ``data validation'' OR ``data verification'') AND (``data pipeline'' OR ETL (extract, transform, load) OR ELT (extract, load, transform) OR ``data integration'' OR ``database migration'' OR ``ML pipeline'') AND (test* OR validat* OR verif* OR reconcil* OR constraint* OR oracle* OR expectation* OR observability). The protocol defined three further query families (oracle and testing, inference and generation, snapshot and provenance). They were not run in any database.

Table~\ref{S-tab:sources} gives the access outcome per source. Four sources were exported: IEEE Xplore, Web of Science, SpringerLink and ScienceDirect, yielding 4{,}636 parsed records. The ACM Digital Library returned 3{,}052 results but batch export required a subscription feature, and no Scopus document search was available. SpringerLink returned 13{,}007 results within the window, and the export contained the first 1{,}000 of them (7.7\%), a non-random subset in which all 973 Springer-only records lack an abstract. ScienceDirect rejected the full string (a limit of eight Boolean connectors), so an adapted three-clause query was used. The window was 2010 to 2026, applied by publication year after export because the IEEE interface did not apply it. Raw counts are interface counts and are not additive.

\begin{table}[!t]
\caption{Information sources and access outcome}
\label{S-tab:sources}
\centering\footnotesize
\begin{tabular}{@{}lrl@{}}
\toprule
Source & Results & Export outcome \\
\midrule
IEEE Xplore & 764 & complete \\
ACM Digital Library & 3{,}052 & not exported \\
Scopus & n/a & no access \\
Web of Science & 298 & complete \\
SpringerLink & 13{,}007 & 1{,}000 exported \\
ScienceDirect & 2{,}574 & complete, adapted query \\
\bottomrule
\end{tabular}
\end{table}

Supplementary sources filled part of the gap. Scholarly interfaces (OpenAlex, Crossref, DBLP, arXiv, Semantic Scholar) returned HTTP 403 from the execution environment on 27 October 2026, so web searches and page fetches were used to locate landmark and recent studies; the search log holds 46 entries, including the blocked calls. A curated list of 79 landmark records was resolved by hand (65 not already in the corpus; 44 in the final set), and one backward snowballing round was recorded (70 candidates). These routes added 196 records that were not in the database corpus: 65 from the landmark list, 69 from web search, 47 from snowballing and 15 from the pilot set. They were selected by judgment and are not a sample of any population.

To size the coverage gap, we ran the core query against the OpenAlex title and abstract index on 6 December 2026 (publication years 2010 to 2026), after the corpus was frozen. It returned 1{,}275 works. Matched by DOI or normalized title, 281 of them are in the 4{,}474 screened records and 994 are not. Of the 994, 387 are repository deposits or have no source, 41 are Elsevier, 16 Springer, 7 IEEE and 3 ACM publications, and 540 come from other publishers. These works were not screened and are not part of any count in this article. The check shows that the screened corpus misses part of what an open index returns for the same query, mostly outside the major computing publishers; the query, the result list and the matching script are in the supplement.

\subsection{Eligibility}
\label{S-sec:method:eligibility}

A study is eligible when it proposes, evaluates, surveys or formalizes a mechanism that validates data produced, moved or transformed by a pipeline, or a transferable oracle or testing concept for it, and when validation is the contribution or a clearly described component. Domain applications are admitted only as case evidence, with a cap of about 15 records, which the final set exceeds (17 case-evidence records). Out of scope by default are integrity auditing by cryptographic or storage means, cleansing or repair without a validation decision, model-performance validation, and generic governance. Secondary studies are never excluded for being secondary. Grade A marks core studies, grade B adjacent studies or case evidence, and grade C studies outside scope. Full-text exclusions carry one primary reason code.

\subsection{Selection Process}
\label{S-sec:method:selection}

Selection ran in three stages, each performed by a single language-model assessor. The first, OpenAI Codex (the logs record no model version), screened the 4,474 unique records on title and abstract in 355 batches after the calibration. It advanced 786, excluded 941 and left 2,747 undecided. Of the undecided records 1,119 had no abstract and were retained by construction, so only 1,727 records received an informative decision. Retrieval was limited to open-access copies. A full-text assessment covers 265 records and produced 89 includes, 23 excludes and 153 unresolved. The files do not record how the 265 assessments divide between advanced and retained records.

The second assessor (Claude Sonnet 5.5) regraded the corpus against the rubric of Section~\ref{S-sec:method:eligibility}. For 2,228 records it read the title and the opening of the abstract, a few hundred characters, so a decision that depended on later text could not be made and grade A records may have been missed; it read the title and a partial abstract for 7 more, graded 632 by a keyword rule, carried over 941 earlier excludes, and left 666 ungraded because no usable abstract existed. In total 2,239 of the 4,474 records (50\%) were not read at this stage. Of the 89 full-text includes of the first stage, 12 were graded A, 3 B, 72 C and 2 unknown, so the first-stage include list is not used as the corpus.

The third stage graded the 196 records from supplementary routes on title, venue, extraction notes and the assessor's recall of the literature, because no abstracts were available. The final set contains 250 records: 118 from the database corpus and 132 (53\%) from supplementary routes. Of these, 201 are grade A (182 primary studies and 19 reviews) and 49 are grade B (17 case-evidence records and 32 reviews). Bibliographic details were verified against a record page or a database export for 203 of the 250, and the other 47 (19\%) are unverified reference strings that are inside the counted 250; none of them is cited. A further 86 rest on database-export metadata alone. Separately, every work cited in this article was checked on 6 December 2026 against Crossref, OpenAlex or arXiv metadata for title, year and first author, and corrected where a later published version existed; a book and a technical report without a registered DOI were checked against catalogue records or the issuing institution. Eleven of the 126 coded records are not cited: two 2026 records (Tang and Chopra) could not be located by a title search on 28 October 2026, and nine carry no author in the working-file key. They were coded from abstracts held in the corpus and are counted in the matrix, and Section~\ref{S-sec:taxonomy:matrix} also reports the counts without them.

Human checking is partial. The first author reports a title and abstract re-assessment of 499 records drawn from all three first-stage decisions (69 Advance, 258 Retain and 172 Exclude by the AI register). The working file of that re-assessment differs from the AI register in 12 decisions (Exclude to Retain 5, Retain to Exclude 5, Retain to Advance 2), and none of the 69 advanced records changed. The file does not record the sampling frame or the reviewer of each row, so we report the re-assessment and do not use it as validation evidence. The 786 advanced records were not systematically re-checked, and the full-text decisions had no human check. Screening was therefore not dual and independent.

Screening was therefore LLM-assisted, with verification by a single human reviewer, the first author, limited to the checks described above. No second human reviewer took part, and no inter-rater reliability statistic is reported for the relevance grades. the threats-to-validity section of the main article lists this as a limitation and a threat to validity.

\subsection{Extraction}
\label{S-sec:method:extraction}

Extraction followed the fields of the protocol: evidence type, expected-behavior source, observation granularity, meaning of acceptance, what a pass does not establish, assumptions, evaluation design, false rejection and human effort, each with an evidence location where a full text was read. Structured extraction exists for 41 studies, most of them landmark works, in addition to the 22-record pilot matrix; the second coding pass read selected sections, not whole papers, of 7 local full texts. For the remaining records, coding rests on abstracts or page-level reads. Axis A and evidence types were coded by one assessor (Claude Sonnet 5.5) in two passes, the second of which covered the 121 records that the first had left uncoded. No second coder or agreement statistic exists. The result is 126 coded records, 108 not classifiable because they contain no inspectable acceptance rule, and 16 with no retrievable text. By basis, recomputed from the deposited coding table, 187 of the 250 records (75\%) were coded from an abstract, 36 (14\%) from selected sections of a full text or an extraction entry and 27 (11\%) from the title alone (shares rounded). Web-page summaries produced by a fetch tool underlie 20 of the 50 second-pass codes, and up to 14 first-pass codes carry a web read in their basis; both are counted above under the abstract basis.

\subsection{Synthesis}
\label{S-sec:method:synthesis}

The synthesis is deductive. The two-axis framework of Section~\ref{S-sec:taxonomy} was derived from the research questions and the pilot literature before the corpus was coded, and Axis B was revised during coding (multiset and cross-execution levels added, a comparison-structure attribute dropped). Counts in the matrix are distinct coded records per cell; a record that implements several approaches counts once in each cell, so cell totals exceed the number of records. The matrix describes the coded subset and does not estimate prevalence. The 108 records that are not classifiable are studies for which no acceptance rule could be identified.

%% file: app/s04_framework.tex
\section{Conceptual Framework}
\label{S-sec:framework}

This section defines the vocabulary used in the rest of the paper, states a formal model of what a pass can support, and relates the model to the oracle classes of the software-testing literature. The model is an analytical device. It is derived from the review questions and from the pilot literature, not from the coded corpus, and it does not show that any deployed system satisfies its assumptions.

\subsection{Definitions}
\label{S-sec:framework:defs}

A \textbf{consumer requirement} $R$ is a property of a data artifact that matters to an identified use. A \textbf{validation oracle} is the pair of the proposition to be decided, here $R$ or a stated part of it, and an acceptance rule. A \textbf{validation mechanism} computes or collects the evidence, for example a query, an engine or a library. The \textbf{observation} is the information exposed to the decision. The \textbf{acceptance rule} maps the observation to an \textbf{outcome} in $\Omega=\{\text{pass, fail, warning, unknown, unavailable, skipped}\}$. A \textbf{release policy} determines the operational action that follows an outcome. \textbf{Evidence provenance} identifies the requirement source, the reference data or baseline, the implementation and its version, and the lineage on which a result depends.

\begin{figure*}[!t]
\centering
\includegraphics[width=0.92\textwidth]{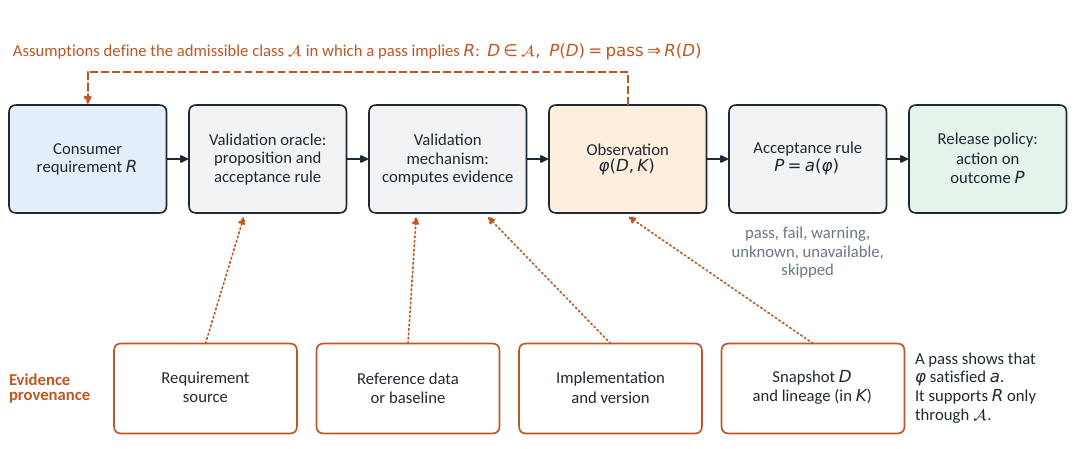}
\caption{Requirement-to-release evidence chain. Assumptions define the admissible class $\mathcal{A}$ in which a pass implies the requirement; provenance inputs determine what the observation and the outcome depend on.}
\label{S-fig:chain}
\end{figure*}

These terms separate roles that tool documentation often merges. A mechanism may compute the wrong observation accurately, an oracle may encode the wrong requirement faithfully, a release policy may accept a known failure, and a correct check may apply to a version that is never published. The label ``failure'' is reserved for a deviation of data or system from a requirement, and an outcome of fail is a different thing. Fig.~\ref{S-fig:chain} shows the chain from requirement to release and the points at which assumptions and provenance enter.

\subsection{Formal Model}
\label{S-sec:framework:model}

Let $\mathcal{D}$ be the set of datasets that the pipeline could deliver for the identified use. For a source-target requirement an element $D\in\mathcal{D}$ is the pair of compared snapshots, and otherwise it is one dataset version. Let $K$ be the supplied context: rule text, thresholds, parameters, identifiers of references and the lineage that the mechanism reads. The requirement is a predicate $R:\mathcal{D}\to\{0,1\}$. A check computes the observation $\varphi(D,K)$, and the acceptance rule $a$ maps it to an outcome:
\begin{equation}
P(D)=a\big(\varphi(D,K)\big)\in\Omega.
\label{S-eq:check}
\end{equation}
Only the outcome pass enters the inference below. The other outcomes are handled by the release policy, and Section~\ref{S-sec:implications} argues that they must not be reported as pass. We fix $K$ throughout, so $\varphi$ and $P$ are functions of $D$.

A pass supports a requirement only within a class $\mathcal{A}\subseteq\mathcal{D}$ of admissible datasets. The class is defined by conditions on $K$ and on the process that produced $D$, and the conditions defining $\mathcal{A}$ must not mention $R$, otherwise the statement is empty. Then
\begin{equation}
D\in\mathcal{A}\;\wedge\;P(D)=\text{pass}\;\Rightarrow\;R(D)
\label{S-eq:inference}
\end{equation}
holds if and only if every observation class that $a$ accepts is contained in $R$ within $\mathcal{A}$: for every observation $o$ with $a(o)=\text{pass}$, $R$ is true on all of $\{D\in\mathcal{A}:\varphi(D,K)=o\}$. The characterization is elementary. It says what must be argued for a pass to support $R$: either the observation resolves the distinctions that $R$ depends on, or $\mathcal{A}$ excludes the datasets on which it does not.

The reviewed literature and the witnesses of Section~\ref{S-sec:witnesses} suggest the following conditions. Three are stated relative to $R$ and are therefore sufficiency conditions on the pair $(\varphi,R)$ and not parts of the $R$-free definition of $\mathcal{A}$: the observation resolves the distinctions that $R$ depends on ($A_\text{obs}$), the reference is authoritative and independent, that is, justified against $R$ ($A_\text{ref}$), and a normalization preserves the consumer-relevant distinctions ($A_\text{norm}$). Six restrict the datasets, the context or the process without mentioning $R$: the snapshots are aligned ($A_\text{snap}$), the null and type semantics are as intended ($A_\text{sem}$), the population is stable ($A_\text{pop}$), the metamorphic relation is valid ($A_\text{rel}$), the sample behind an inferred rule is representative ($A_\text{rep}$), and the rule is authorized ($A_\text{auth}$). The oracle pair of Section~\ref{S-sec:framework:defs} is the acceptance rule $a$ of Eq.~(\ref{S-eq:check}) together with the proposition $R$ of Eq.~(\ref{S-eq:inference}). Writing the conditions in this way converts a vague assurance into a list of obligations that a reviewer can test.

\subsection{Indistinguishability}
\label{S-sec:framework:prop}

\begin{proposition}[Indistinguishability]
Let $a$ and $\varphi$ be deterministic. If two datasets $D,D'\in\mathcal{A}$ satisfy $\varphi(D,K)=\varphi(D',K)$, $R(D)$ holds and $R(D')$ fails, then $P(D)=P(D')$. Hence the check either gives pass to the violating dataset $D'$ or does not give pass to the satisfying dataset $D$.
\end{proposition}

\noindent The proof is one line: $P$ is a function of $\varphi$, so equal observations give equal outcomes. The result is elementary, and its use lies in application. Recomputing the same observation more precisely or more often cannot recover a distinction the observation discards. A remedy must enrich the observation, add and justify assumptions that exclude one of the two cases from $\mathcal{A}$, or weaken the claimed requirement. The proposition is the necessary direction of the characterization above. Two corollaries follow.

\emph{Agreement is not accuracy.} Let $\varphi$ be exact equality of a candidate and a reference. If a defect enters both through a shared upstream computation, the equality holds for the defective candidate. Agreement establishes consistency under the chosen equivalence, and it establishes accuracy only when $A_\text{ref}$ holds, that is, when the reference is justified against $R$.

\emph{Normalization is requirement-relative.} Let $N$ be a normalization and $\sim_R$ the equivalence induced by the consumer requirement. If $N(x)=N(y)$ implies $x\sim_R y$, equality after normalization supports equivalence. The condition is sufficient, and it can fail for a given consumer even when it holds for another. Rounding, case folding, trimming, truncation, null substitution, deduplication and unit conversion each satisfy it for some consumers and violate it for others.

\subsection{Randomized and Approximate Validators}
\label{S-sec:framework:random}

Sampling-based profilers, approximate metrics, statistical tests and learned detectors are not deterministic functions of the data. Let $O_D$ be the distribution of the observation produced from $D$, including its internal randomness, and let $\mathrm{TV}$ denote total variation distance.

\begin{proposition}[Two-point bound]
For any acceptance rule, deterministic or randomized, $|\Pr[\text{accept }D]-\Pr[\text{accept }D']|\le \mathrm{TV}(O_D,O_{D'})$. Hence if $R(D)$ holds, $R(D')$ fails, and the validator falsely rejects $D$ with probability at most $\delta$, it accepts $D'$ with probability at least $1-\delta-\mathrm{TV}(O_D,O_{D'})$, so its detection probability on $D'$ is at most $\delta+\mathrm{TV}(O_D,O_{D'})$.
\end{proposition}

\noindent \emph{Proof.} The probability of acceptance is $\mathbb{E}_{o\sim O_D}[g(o)]$ for some $g$ with values in $[0,1]$, because a randomized rule accepts with a probability that depends on $o$. For such $g$, $|\mathbb{E}_{O_D}g-\mathbb{E}_{O_{D'}}g|\le\mathrm{TV}(O_D,O_{D'})$ by the variational form of total variation. Rejection of $D'$ has probability $1-\Pr[\text{accept }D']\le 1-\Pr[\text{accept }D]+\mathrm{TV}\le\delta+\mathrm{TV}$. \hfill$\square$

\noindent This is the standard relation between level, power and total variation in hypothesis testing~\cite{Lehmann2005Testing}, restated for validators (see Chapter~3 of that text); we claim no novelty for it. Proposition~1 is the case $\mathrm{TV}=0$. The bound makes the trade-off visible: a validator that rarely rejects valid data can detect a requirement-relevant difference only to the extent that its observation distributions differ. A sample that misses the changed rows has $\mathrm{TV}$ close to zero for that change, and no threshold choice compensates. The distance is not estimable from a single run, so the bound becomes actionable only with a benchmark of known differences, which Section~\ref{S-sec:agenda} proposes.

\subsection{Relation to the Oracle Problem}
\label{S-sec:framework:barr}

Weyuker introduced the notion of non-testable programs, for which no practical oracle exists~\cite{Weyuker1982NonTestable}, and Barr et al.\ organize the oracle literature of 694 publications into specified, derived, implicit and human oracles~\cite{Barr2015Oracle}. In their terms a sound oracle never accepts an incorrect behavior, and a complete oracle never rejects a correct one, and they report that an oracle cannot in general be both. Eq.~(\ref{S-eq:inference}) restates soundness relative to $R$ within $\mathcal{A}$, and false rejection is incompleteness. Staats et al.\ frame the observed variables as the oracle data and note that a sound oracle can miss faults in variables it does not observe~\cite{Staats2011Oracles}; $\varphi$ is the corresponding object here. Voas describes PIE, a dynamic failure-based technique concerned with propagation and sensitivity~\cite{Voas1992PIE}; the same concern applies to which observed quantities expose a defect. Jahangirova et al.\ assess assertion quality through false-positive and false-negative counts on five subjects, which indicates that oracle adequacy can be measured~\cite{Jahangirova2016OracleAssessment}.

The authors assign the categories of Section~\ref{S-sec:taxonomy} to the classes of Barr et al.\ as follows: A1 is specified; A2 (pseudo-oracle, N-version agreement), A3 (regression against a prior version), A4 (metamorphic) and A5 (invariant inference) are derived. The individual studies do not use that taxonomy. Two points do not map. Generated specifications (A6) have no class of their own, because a model proposes the expectation and the survey of Barr et al.\ predates language-model generation. Implicit oracles, such as a crashing pipeline, are outside Axis A because they require no stated expectation. The human oracle appears in this paper as the authority status of Section~\ref{S-sec:taxonomy:authority}, not as a source.

%% file: app/s05_taxonomy.tex
\section{Taxonomy of Validation Oracles}
\label{S-sec:taxonomy}

The taxonomy has two axes: Axis A, the source and authority of expected behavior, and Axis B, the information the observation exposes. It was derived from the review questions and the pilot literature before coding, and we apply it to the corpus. We do not treat the coding as a test of the taxonomy, because a single assessor assigned the codes, mostly from abstracts (Section~\ref{S-sec:taxonomy:matrix}). Table~\ref{S-tab:axisA} defines Axis A and Fig.~\ref{S-fig:matrix} reports the coded records by cell.

\subsection{Axis A: Source and Authority of Expected Behavior}
\label{S-sec:taxonomy:A}

Axis A asks where the expectation against which data are judged comes from. The answer does not say whether the expectation is authoritative. An explicit predicate can encode a misunderstanding, a historical pattern can record a defect, and a generated rule can be correct when it restates an authorized specification. Each category therefore carries an authority status, described in Section~\ref{S-sec:taxonomy:authority}.

\begin{table*}[!t]
\caption{Axis A: source of expected behavior}
\label{S-tab:axisA}
\centering\footnotesize
\begin{tabular}{@{}>{\raggedright\arraybackslash\hspace{0pt}}p{0.151\linewidth}>{\raggedright\arraybackslash\hspace{0pt}}p{0.240\linewidth}>{\raggedright\arraybackslash\hspace{0pt}}p{0.193\linewidth}>{\raggedright\arraybackslash\hspace{0pt}}p{0.276\linewidth}@{}}
\toprule
Category & Expected behavior comes from & Authority status & Characteristic authority failure \\
\midrule
A1 specified predicate & A written schema, constraint, contract or business rule & Authorized if the author owned the requirement & Rule encodes a misunderstanding, or the suite is incomplete \\
A2 cross-data reference & A source, replica, peer implementation or reference dataset & Authorized by reference status, rarely stated & Reference shares an error with the candidate \\
A3 historical baseline & Earlier windows, profiles or versions & Unauthorized; inherits the history & History contains the defect \\
A4 structural relation & An invariant or metamorphic relation between executions & Authorized if the relation is justified & Relation holds for a consistently wrong transformation \\
A5 inferred regularity & Constraints or schemas learned from observed data & Proposal until authorized & Sample was faulty or unrepresentative \\
A6 generated specification & Rules proposed from text, metadata, samples or prompts by a model & Proposal until authorized & Rule is plausible, executable and unauthorized \\
\bottomrule
\end{tabular}
\end{table*}

\subsection{Axis B: Information Observed}
\label{S-sec:taxonomy:B}

Axis B records what the observation exposes: scalar (S), aggregate (Ag), marginal (M), joint or relational (J), entity-level (E), multiset (MS), full state (F) and cross-execution (XE). The levels form a partial order and not a ladder. A full state determines every other level of the same data, a joint observation determines its marginals, and entity-level and joint observations are not comparable. Cross-execution observes a relation between the outputs of two executions and not a property of one dataset, so it sits outside that order. The multiset level separates comparisons that keep multiplicity from set comparisons that discard it (witness C3). The order describes information content and not adequacy: as an example, a full-state comparison against a corrupted reference observes more than a scalar and may establish less about accuracy than a small independently governed predicate. When the material read does not say what is observed, the code is ``not stated''.

A comparison-structure attribute (single state, cross-data, cross-execution, temporal) is implied by Axis A and the cross-execution level, so it is not reported as a separate dimension.

\subsection{Authority Status}
\label{S-sec:taxonomy:authority}

Authority separates an authorized requirement from a proposal. A human review is not an oracle source in this scheme. It is the act that moves an inferred or generated expectation from proposal to authorized, and it is meaningful only when the reviewer has the information needed for the decision. Acceptance without that information is a policy event and not a test result. Authority is assigned by default per category in Table~\ref{S-tab:axisA}, and it was also coded per record in the second coding pass, which covers 50 of the 126 coded records. The coding rule records authority for A1 as authorized when developers or domain owners supply the rule, and as unspecified when the abstract is silent, so the statistic may be partly a function of Axis A. Of those 50, 30 are coded authorized, 10 unauthorized proposals and 10 unspecified. The 75 records coded in the first pass carry no per-record authority code, so no authority statistic is reported for them.

\subsection{Coding and Population of the Matrix}
\label{S-sec:taxonomy:matrix}

\begin{figure*}[!t]
\centering
\includegraphics[width=0.8\textwidth]{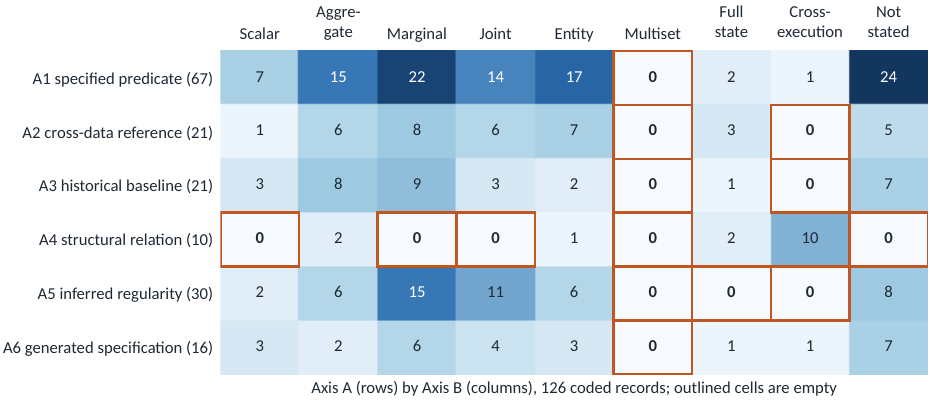}
\caption{Distinct coded records per cell of Axis A by Axis B (126 coded records of 250; single coder). A record with several codes counts once in each cell. Row labels give distinct records per category. Outlined cells are empty. The cross-execution column is empty outside A4 and A6 by definition.}
\label{S-fig:matrix}
\end{figure*}

Of the 250 records, 126 carry an Axis A code, 108 are not classifiable because no inspectable acceptance rule exists (reviews, position and vision papers, qualitative studies, test generation whose oracle is not stated, diagnosis work), and 16 have no retrievable text. Recomputed from the deposited coding table, the basis across all 250 records is an abstract for 187 (75\%), selected sections of a full text or an extraction entry for 36 (14\%) and the title alone for 27 (11\%). Among the 126 coded records the shares are 99 abstract-based (79\%) and 27 full-text or extraction-based (21\%), with no title-only codes. A single assessor coded the records in two passes, 75 in the first and 50 in the second, with no second coder and no agreement statistic. Web-page summaries produced by a fetch tool underlie 20 of the 50 second-pass codes and are counted in the abstract basis. Confidence was recorded only for the second pass (high for 8, medium for 27 and low for 15 of the 50); the 75 first-pass codes carry none. Excluding the 15 low-confidence codes leaves no further cell of Fig.~\ref{S-fig:matrix} empty. Eleven coded records are not cited: Tang and Chopra could not be located, and nine carry no author in the working-file key. Without them the matrix holds 115 coded records (A1 61, A2 19, A3 18, A4 9, A5 27, A6 13), and the Axis B level is not stated for 40 of them.

Of the 126 coded records, 94 have a single Axis A value and 32 several. Counted by distinct records per category, the sources are A1 for 67 records, A5 for 30, A2 and A3 for 21 each, A6 for 16 and A4 for 10. The Axis B level is not stated for 43 of the 126 (34\%). Coverage is uneven by record role (Table~\ref{S-tab:rolexa}): 41 coded records are data quality systems and 6 are metamorphic-testing records, so a category count reflects the composition of the corpus as much as the literature. The matrix describes the coded subset and does not estimate prevalence.

\begin{table}[!t]
\caption{Coded records by assigned role and Axis A (any position; one record may appear in several columns)}
\label{S-tab:rolexa}
\centering\footnotesize
\begin{tabular}{@{}lrrrrrrr@{}}
\toprule
Role & n & A1 & A2 & A3 & A4 & A5 & A6 \\
\midrule
Data quality system & 41 & 31 & 3 & 8 & 0 & 16 & 2 \\
ETL testing & 19 & 9 & 9 & 1 & 4 & 1 & 2 \\
Constraint inference & 14 & 6 & 0 & 0 & 0 & 9 & 1 \\
Case evidence & 14 & 10 & 5 & 0 & 0 & 0 & 2 \\
LLM generation & 9 & 0 & 0 & 0 & 1 & 1 & 9 \\
Drift and monitoring & 8 & 1 & 0 & 8 & 0 & 0 & 0 \\
ML validation & 8 & 4 & 1 & 4 & 0 & 2 & 0 \\
Metamorphic testing & 6 & 0 & 1 & 0 & 5 & 0 & 0 \\
Foundational oracle & 4 & 4 & 1 & 0 & 0 & 1 & 0 \\
Data contract & 2 & 2 & 0 & 0 & 0 & 0 & 0 \\
Related review & 1 & 0 & 1 & 0 & 0 & 0 & 0 \\
\bottomrule
\end{tabular}
\end{table}

We draw three observations from the counts, and each is a hypothesis. First, A1 is the largest category with 67 of the 126 coded records. Because data quality systems are the largest role in the corpus and are mostly coded A1 (31 of 41), this says more about the corpus composition than about practice. Second, the Axis B level is not stated for 24 of 67 A1 records, 7 of 16 A6, 5 of 21 A2, 7 of 21 A3 and 8 of 30 A5, and for none of the 10 A4 records. These differences may come from what abstracts report. Third, the empty cells are the multiset column (no coded record states that it keeps multiplicity), A4 with scalar, marginal or joint observations (none of the 10 A4 records), and A5 and A3 with full state, apart from one A3 record. The multiset column is empty partly by construction, since the first pass had no multiset code and multiplicity is rarely stated in abstracts. Section~\ref{S-sec:agenda} treats these zeros as places to search.

\subsection{Evidence Types}
\label{S-sec:taxonomy:evidence}

The corpus is heterogeneous in what it can support. Among the 126 coded records the evidence types are system papers (71), empirical studies (19), experience reports (11), case reports (11), theory (5), documentation (4), vision papers (2), position papers (2) and a survey (1). The empirical studies include any empirical design, and the coding scheme has no separate category for controlled evaluation. Section~\ref{S-sec:evidence} therefore states the evidence type of each study it cites, and no statement about a family rests on a count of studies alone.

%% file: app/s06_evidence.tex
\section{Evidence Synthesis by Oracle Family}
\label{S-sec:evidence}

This section reports, for each family of approaches, what the observation is, what a pass establishes, what it does not establish, and which assumptions connect it to a consumer requirement. Evidence types follow the labels of the extraction (system paper, experience report and so on). A statement about what a family does not establish comes from the cited study, from the formal model of Section~\ref{S-sec:framework}, or from a witness of Section~\ref{S-sec:witnesses}, and the text says which. The cells of Table~\ref{S-tab:families} are our interpretation and are not findings of the cited studies. The families are application families. Section~\ref{S-sec:taxonomy} classifies the same literature by Axis A, and Table~\ref{S-tab:rolexa} joins the two. Examples from that table: drift and monitoring records are all A3 (8 of 8), and data quality systems carry A1 in 31 of 41. Table~\ref{S-tab:families} summarizes the families; the subsections give the evidence.

\begin{table*}[!t]
\caption{Oracle families: what a pass establishes and what it does not}
\label{S-tab:families}
\centering\scriptsize
\setlength{\tabcolsep}{3.5pt}
\renewcommand{\arraystretch}{1.08}
\begin{tabular}{@{}>{\raggedright\arraybackslash\hspace{0pt}}p{0.109\linewidth}>{\raggedright\arraybackslash\hspace{0pt}}p{0.130\linewidth}>{\raggedright\arraybackslash\hspace{0pt}}p{0.135\linewidth}>{\raggedright\arraybackslash\hspace{0pt}}p{0.141\linewidth}>{\raggedright\arraybackslash\hspace{0pt}}p{0.167\linewidth}>{\raggedright\arraybackslash\hspace{0pt}}p{0.188\linewidth}@{}}
\toprule
Family & Observes & A pass establishes & Does not establish & Assumptions; false-confidence mode & Studies \\
\midrule
Specified predicates, schemas, contracts & Violations of declared conditions & Structural conformance of the checked batch & Completeness or correctness of the rule suite; consumer fit & Rule encodes intent; null semantics. Type-valid but wrong values & \cite{Schelter2018Deequ,Caveness2020TFDV,Sinthong2022DQDF,Ahmetaj2025SHACL} \\
Reconciliation and migration & Counts, keys, rows across systems & Agreement under the comparison's normalization & Source correctness; shared-logic faults; agreement beyond the snapshot & Authoritative source; aligned snapshots. Matching totals read as matching content & \cite{Mekterovic2011ETL,Brkic2018Integration,Raju2024Reconciliation,Zhang2023RESTORE} \\
ETL and database testing & Outputs of declared test cases & Declared cases passed on the test data & Coverage of production variety & Representative test data. Passing suite read as validated pipeline & \cite{Homayouni2018ETL,Santos2017LoadTests,Arshad2023BigDataTesting} \\
Historical, statistical, drift & Distance to a reference window & No detectable change at the chosen power and threshold & Change below power; correctness of the window & Reference window valid. Quiet detector read as stable data & \cite{Rabanser2019Shift,Singh2026Drift,Pullu2026Joint,Shankar2022Observability} \\
Metamorphic, differential, DBMS & Relations between executions or query forms & Relation held on the inputs tried & Correctness when both sides share a fault & Relation set adequate. No relation violated read as correct & \cite{Segura2016Metamorphic,Rigger2020PQS,Rigger2020NoREC,Mang2025Argus} \\
Inferred regularities and discovery & Conformity to a learned pattern or constraint & Conformity to the inferred regularity & Authority and completeness of the learned set & Sample correct and representative. Learned rule encodes sample defects & \cite{Chiang2008Rules,Song2021AutoValidate,Chen2025AutoTest,Li2022Data} \\
ML data validation & Schema and statistics against earlier data & Batch conforms to an inferred expectation & Absence of model-relevant defects & Training data was sound. Flags without impact and silent impact & \cite{Breck2019Validation,Schelter2021Jenga,Lwakatare2021Adopting,Yao2025NBTest} \\
Lineage, provenance, human review & Origin, history, a person's acceptance & Nothing about validity; a role authorized an item & Validity of traced data; adequacy of the reviewer's information & Capture complete; reviewer informed. Traceability or approval read as trust & \cite{Herschel2017Provenance,Farid2016CLAMS,Sultanum2024DataGuards} \\
\bottomrule
\end{tabular}
\end{table*}

Passes from different families are not independent evidence. Consider four passing checks: two reconciliations compare against a reference table built from an upstream transformation $T$, a baseline check uses earlier runs of the same $T$, and a specified predicate depends only on the requirement source. A defect in $T$ reaches three of the four checks through their references, so three passes agree because they share a dependency, and the fourth is the only one whose expected behavior is independent of $T$. Counting passes therefore says less than tracing what each depends on.

\subsection{Specified Predicates, Schemas and Contracts}
\label{S-sec:evidence:specified}

A specified predicate observes violations of a declared condition, and a pass establishes that the checked batch conforms to it. Schelter et al.\ describe a system paper in which declarative constraints are evaluated as computed metrics on Spark, with constraint suggestion from a profile and anomaly detection on metric history~\cite{Schelter2018Deequ}. The evaluation covers scalability, constraint suggestion on a sample and a qualitative anomaly case study. It does not report false rejection for a pipeline, and the authors note that suggested constraints may not hold on future data. TensorFlow Data Validation (TFDV) and its predecessor paper describe schema, skew and drift checks in production pipelines at one company~\cite{Caveness2020TFDV,Breck2019Validation}. In the abstracts and descriptions we read, adoption by many teams is reported and no detection or error-rate result is given; we did not read the TFDV paper in full, and read its predecessor in full only for the production example cited in the introduction of the main text.

A pass of this family does not establish that the rule suite is complete or correct. Tute et al.\ state in their case report on pediatric intensive-care data, where about 28 million entries were checked against information-model constraints, that such checks cannot constitute a complete quality assessment~\cite{Tute2019CIM}. Foidl et al.\ mined issue data and report incorrect data types as the most frequent root cause, at 33\% of the issues analyzed~\cite{Foidl2024PipelineQuality}; this is consistent with the prominence of schema checks, and it shows that a type check addresses one cause class. The share rests on 100 issues from 11 projects. Encoding adds a second boundary. In SQL, \texttt{NOT(amount >= 0)} returns no row for a null amount, because the comparison is unknown, so a zero-row result supports only the query that was run (witness C1). Consumer fit is a third. Priestley et al.\ organize data-quality requirements by machine-learning pipeline stage~\cite{Priestley2023Requirements}, and interviews with data producers and consumers report that consumers need validation of their own~\cite{Sultanum2024DataGuards}. Data-smell studies catalogue predefined anti-patterns~\cite{Shome2022Data,Golendukhina2022Preliminary}, and data-contract practice is documented mostly outside the coded literature: two of the 250 records carry the data-contract role~\cite{Jones2023Contracts}.

\subsection{Reconciliation and Migration}
\label{S-sec:evidence:reconciliation}

Reconciliation compares a candidate with a reference under a chosen scope, alignment and representation. A pass establishes agreement under that choice. Mekterovi\'c and colleagues describe black-box comparison of source, staging and warehouse datasets~\cite{Mekterovic2011ETL}, and Brki\'c and Mekterovi\'c give a time-constrained algorithm for comparing a source table with the inverse-transformed warehouse table~\cite{Brkic2018Integration}. The extraction entry for that study records a pass condition of no difference within the time budget and an assumption that each fact record corresponds to one source record; the abstract states neither. Raju et al.\ report a reconciliation strategy for migration~\cite{Raju2024Reconciliation}, and Matthes et al.\ a migration process model~\cite{Matthes2011Migration}.

Zhang et al.\ report an industrial experience with validation of geodemographic data preparation that compares a new vintage with an old one against configured thresholds, and a practitioner survey~\cite{Zhang2023RESTORE}. In the arXiv version, which is the one read, a test failure means that the new vintage differs in an unexpected way; that a failure does not show a defect is our gloss. The case shows that a cross-vintage comparison is a discrepancy detector and that the reference is a prior state, not an authority. A validation of a common data model for drug-safety research lists faults found after converting commercial databases, including a rounding error for drug quantities less than one~\cite{Overhage2011OMOP}. That is an instance of the class of witness C6, and the paper does not report a prior check that passed. Domain reports on sensor series, imaging data and public-health pipelines describe checks in use, and one describes a human validation step as still needed~\cite{Gaythorpe2023Data}; at abstract level none reports a passing check that hid a violation.

Counts and totals are screening signals that do not preserve entity assignments (C2). Set equality discards multiplicity (C3). Exact agreement reproduces a defect that both sides share (C5). In a preprint of our own, a self-citation, all three curated tables matched after a DuckDB to Snowflake migration~\cite{Gargouri2026ELT}; that result assumes a correct clean snapshot and an adequate normalization and is not used as evidence for the framework. A reconciliation result therefore supports a requirement only if the reference is justified against it, the snapshots are aligned, and the normalization preserves the relevant distinctions.

\subsection{ETL and Database Testing}
\label{S-sec:evidence:etl}

ETL testing observes the outputs of declared test cases, and a pass establishes that those cases passed on the test data. Homayouni distinguishes target-only data-quality tests from source-target balancing tests in a doctoral-symposium paper, which rests on different observations for the two~\cite{Homayouni2018ETL}. Later work presents functional ETL testing methodologies~\cite{Homayouni2024ETL} and a classification of data-warehouse testing~\cite{Homayouni2019DWTesting}. Golfarelli and Rizzi propose a warehouse-testing methodology, and its abstract reports no evaluation~\cite{Golfarelli2009DWTesting}. Santos et al.\ evaluated automated loading tests in a controlled industrial experiment~\cite{Santos2017LoadTests}.

Secondary studies in this family organize techniques. Arshad et al.\ identify 41 primary studies from 1{,}838 records and report that challenges concentrate at the MapReduce validation phase~\cite{Arshad2023BigDataTesting}. They also note that deciding actual against expected results remains difficult. A passing suite does not establish coverage of production data variety.

\subsection{Historical, Statistical and Drift Checks}
\label{S-sec:evidence:drift}

Historical and statistical checks observe the distance between current data and a reference window, and a pass establishes that no change was detectable at the chosen power and threshold. The reference inherits the defects of its history. Rabanser et al.\ compare shift-detection methods on several datasets with synthetic shifts and report that two-sample testing with pre-trained classifiers for dimensionality reduction performed best~\cite{Rabanser2019Shift}. Singh measures the false-alarm rates of five detectors under continuous monitoring~\cite{Singh2026Drift}, and Pullu et al.\ report a true-positive rate of 80.4\% and a false-positive rate of 3.2\% at 137.5 million rows~\cite{Pullu2026Joint}. The Pullu figures are averages for one method over four drift types in a strong-drift regime at a calibrated threshold, and both studies are preprints. Reporting the two rates together makes both sides of the trade-off visible, as Proposition~2 makes explicit.

Observability work reframes validation as continuous. Shankar and Parameswaran describe a vision with a prototype and no evaluation of its estimators~\cite{Shankar2022Observability}. A drift survey supplies the conceptual base~\cite{Gama2014Drift}. Silence from a monitor establishes that monitored indicators stayed within thresholds over the window observed; it does not establish that unmonitored properties are intact.

\subsection{Metamorphic, Differential and Property-Based Testing}
\label{S-sec:evidence:meta}

A metamorphic relation compares two executions, and a pass establishes that the relation held for the inputs tried, with no correct output required. Segura et al.\ survey 119 primary studies and discuss that relation satisfaction does not imply correctness, since a relation can hold for a faulty program~\cite{Segura2016Metamorphic}. Chen et al.\ review the field~\cite{Chen2018Metamorphic}. Differential testing is an established software testing technique~\cite{McKeeman1998Differential}, and the A2 category resembles it in using another artifact as the reference (the authors' analogy). QuickCheck-style property-based testing checks stated properties on generated inputs~\cite{Claessen2000QuickCheck}. Database engine testing offers transferable oracle constructions: pivoted query synthesis, non-optimizing reference construction and ternary logic partitioning build oracles without a reference engine~\cite{Rigger2020PQS,Rigger2020NoREC,Rigger2020TLP}, and Argus verifies LLM-generated query-pair oracles with a SQL solver~\cite{Mang2025Argus}.

These studies target defects of the engine, not defects of pipeline data, so their transfer to data validation remains open. Of the 10 records coded A4, 3 concern general software testing and 7 concern data processing, so evidence on pipelines is limited in the coded set. MetaCDP defines ten metamorphic relations and applies them to an e-commerce data pipeline, where they exposed erroneous behaviors; it is coded A4 with cross-execution observation from its abstract, and the abstract does not say which properties of the outputs the relations compare~\cite{Rehman2024MetaCDP}. Property-based testing has been applied to Spark and Spark Streaming programs~\cite{Riesco2019SparkPBT,Wu2026DiscPBT}, and one doctoral-symposium paper proposes a metamorphic testing pipeline~\cite{DuqueTorres2023MTPipeline}. Each relation has preconditions: top-$k$ results change under ties, distinct counts are not additive across overlapping partitions, and floating-point aggregation can depend on order. A valid relation is a partial oracle, since a wrong constant scaling preserves linear relations.

\subsection{Inferred Regularities, Discovery and Profiling}
\label{S-sec:evidence:inferred}

A profile describes data and becomes an oracle only when its output is adopted as expected behavior, at which point it is a proposal and not an authorized requirement. Discovery of quality rules and constraints runs from conditional dependencies to denial constraints~\cite{Chiang2008Rules,Fan2008CFD,Chu2013DenialConstraints}. In software testing, invariant inference of this kind is known to yield incorrect or irrelevant invariants~\cite{Ernst2001Daikon,Barr2015Oracle}.

Three evaluations bear on false rejection, although precision is not itself a false-rejection rate. Song and He learn patterns from data lakes and report precision of 0.961 and 0.963 and recall of 0.880 and 0.915 on a programmatic and a manual benchmark for the cases where a pattern applies, and use a false-positive rate of 0.1\% as an example setting~\cite{Song2021AutoValidate}. Patterns were inapplicable to 429 of 1{,}000 benchmark cases, and the authors report that TFDV raised false alarms on more than 90\% of string columns and Deequ on more than 20\%. Chen et al.\ learn semantic-domain constraints from table corpora, set a false-positive budget and measure recall on synthetic errors, and the main text read reports no measured benchmark false-positive rate~\cite{Chen2025AutoTest}. Chen et al.\ count false alarms on clean decisions for a task-aware test generator: in one benchmark 112 of 827 clean decisions for PrismaDV with one model against 693 for Deequ~\cite{Chen2026PrismaDV}. In both cases the learned set inherits the sample. A pass establishes conformity to the inferred regularity and nothing about whether future valid data will conform (witness C8).

\subsection{Machine-Learning Data Validation}
\label{S-sec:evidence:ml}

Production validation for machine learning compares incoming batches with a schema or statistics inferred from training or earlier data, and a pass establishes conformity to that expectation.

The false-alarm side has numbers. Schelter et al.\ stress a TFDV schema with 250 random corruptions and report that 39 were flagged although model performance stayed above the threshold~\cite{Schelter2021Jenga}; the stress test used one binary task. Yao et al.\ generate regression-style assertions from observed runs of 585 Kaggle notebooks, and report a mutation kill rate of 72.21\% with a 100\% pass rate and a user study with 17 developers~\cite{Yao2025NBTest}. Such assertions treat observed behavior as correct. Lwakatare et al.\ report an action-research adoption of automated validation in an industrial project, with three practices, three benefits and two barriers~\cite{Lwakatare2021Adopting}. Evidence in this family consists of industrial systems, preprint benchmarks and one action-research report, and a pass does not establish that model-relevant defects are absent.

\subsection{Lineage, Provenance and Human Review}
\label{S-sec:evidence:human}

Lineage and provenance explain where a value came from. They establish nothing about correctness; they support diagnosis after a failure and snapshot alignment before a comparison. Provenance has been surveyed and formalized~\cite{Herschel2017Provenance,Cheney2009Provenance}. The search did not target change data capture or snapshot consistency, so the corpus says nothing about their treatment as an oracle precondition; the silence reflects the search scope.

Human review enters as authorization. Farid et al.\ describe a system in which a person validates discovered constraints, known here from a third-party summary~\cite{Farid2016CLAMS}, and interviews report that consumers need their own validation~\cite{Sultanum2024DataGuards}. A pass in this family establishes that a named role accepted a rule, a result or a release. It does not establish that the person had the information the decision required. Acceptance without that information is a policy event and should not be reported as a test result.

%% file: app/s07_witnesses.tex
\section{Oracle-Insufficiency Witnesses}
\label{S-sec:witnesses}

A witness is a finite constructed counterexample to an implication of the form ``the check passes, therefore the requirement holds''. Eight witnesses, C1 to C8, accompany the review, and Table~\ref{S-tab:witnesses} lists them. Each fixes a requirement $R$, a context $K$, an observation $\varphi$, an acceptance rule $a$, the assumptions $A$, a passing or ambiguous case, the distinction the observation misses, and a strengthening. The witnesses establish limits of inference. They do not estimate how often any of these conditions occurs, they do not compare products, and they are not an eight-case detection benchmark. C1 to C4 are textbook pitfalls and we cite no documented real instance of them; they are pedagogical. A reported instance of the class of C6 appears in Section~\ref{S-sec:evidence:reconciliation}.

\subsection{Classification}
\label{S-sec:witnesses:class}

The witnesses fall into two groups. In C1 to C6 the check passes while the requirement is violated, so a pass hides a violation. In C7 and C8 the check fails while the requirement holds, so the outcome is a false alarm: in C7 two faithful copies are compared at different versions, and in C8 an inferred rule rejects a valid unseen value. The first group bears on false confidence, and the second may bear on false rejection in practice. A late-arrival variant of C7 belongs to the first group and shows why the cutoff semantics are part of the requirement: an aligned comparison on ingestion time passes while a consumer requirement defined on event time is violated.

\begin{table*}[!t]
\caption{Witnesses C1 to C8}
\label{S-tab:witnesses}
\centering\footnotesize
\setlength{\tabcolsep}{3.5pt}
\renewcommand{\arraystretch}{1.08}
\begin{tabular}{@{}>{\raggedright\arraybackslash\hspace{0pt}}p{0.029\linewidth}>{\raggedright\arraybackslash\hspace{0pt}}p{0.161\linewidth}>{\raggedright\arraybackslash\hspace{0pt}}p{0.172\linewidth}>{\raggedright\arraybackslash\hspace{0pt}}p{0.193\linewidth}>{\raggedright\arraybackslash\hspace{0pt}}p{0.135\linewidth}>{\raggedright\arraybackslash\hspace{0pt}}p{0.151\linewidth}@{}}
\toprule
Id & Requirement $R$ & Observation and rule & Witness & Missed distinction & Strengthening \\
\midrule
C1 & Every amount is present and $\ge 0$ & Rows returned by \texttt{NOT(amount >= 0)}; pass if none & One row with a null amount & Null value & \texttt{amount IS NULL OR amount < 0} \\
C2 & Balances equal per account & Row count and total; pass if both equal & $\{A{:}10,B{:}20\}$ against $\{A{:}20,B{:}10\}$ & Entity assignment & Key-aligned comparison \\
C3 & Same values with same multiplicity & Set and row count; pass if both equal & $[A,A,B]$ against $[A,B,B]$ & Multiplicity & Multiset comparison \\
C4 & Every row has $x=y$ & Marginals of $x$ and $y$ against a baseline & Rows $(0,1),(1,0)$ against $(0,0),(1,1)$ & Joint relation & Joint distribution or the relation \\
C5 & Amount follows the authorized unit rule & Candidate equals reference & Both copies scale EUR by 10, not 100 & Shared upstream error & Compare with an independent expected value \\
C6 & Equal at the consumer's precision & Equality after normalization $N$ & Seven normalizations (Table~\ref{S-tab:c6}) & Distinction erased by $N$ & State $N$ and the consumer equivalence \\
C7 & Target faithful to the source at the same cutoff & Equality with the current source & Event ingested between the two reads & Version difference & Align snapshot or cutoff identifier \\
C8 & Status in $\{$pending, complete, refunded$\}$ & Inferred domain from a sample & Valid value \emph{refunded} rejected & Valid unseen value & Authorized domain \\
\bottomrule
\end{tabular}
\end{table*}

\subsection{Executable Artifact}
\label{S-sec:witnesses:artifact}

The witnesses are implemented in a short Python script that needs only the standard library and, for an optional second engine, DuckDB. The script evaluates the requirement with code that does not call the observation or the acceptance rule, and it reports five fields per case: \texttt{check\_passes}, \texttt{requirement\_holds}, \texttt{false\_alarm}, \texttt{pass\_hides\_violation} and \texttt{strengthened\_check\_passes}. Every witness has at least one control on which the weak check and the requirement agree. For C6 the requirement precision is a parameter, so the pair $(1.231,1.234)$ is a witness for a consumer who needs three decimals and a control for one who needs two. In C5 the candidate and the reference use two code paths that read one shared factor table with an error for EUR, and the expected value comes from an independent table of ISO 4217 minor-unit exponents. A control with an independent correct reference shows the check failing.

The artifact has limits that the reader should know. For C5, for six of the seven normalizations of C6 and for C8 the strengthened check is the requirement restated, so the assertion that it separates the cases validates the test code and does not show that the strengthening suffices in general. For C7 the requirement is defined over an event log built together with the target, so it mirrors the construction. The change history of the script, which corrected earlier defects, is recorded in the artifact documentation.

\begin{table}[!t]
\caption{C6: normalizations that pass while the requirement fails}
\label{S-tab:c6}
\centering\footnotesize
\begin{tabular}{@{}>{\raggedright\arraybackslash}p{2.2cm}>{\raggedright\arraybackslash}p{5.6cm}@{}}
\toprule
Normalization & Pair accepted by the check \\
\midrule
Rounding to 0.01 & 1.231 and 1.234, for a consumer needing 0.001 \\
Case folding & AB-17 and ab-17 as case-sensitive keys \\
Whitespace trim & fixed-width code with and without padding \\
Timestamp truncation & two times 23 h 59 min 58 s apart on the same day \\
Null substitution & NULL and the empty string \\
Deduplication & $[A,A,B]$ and $[A,B]$ as multisets \\
Currency conversion & 10.00 USD and 9.20 EUR at a fixed rate \\
\bottomrule
\end{tabular}
\end{table}

The recorded run (Python 3.13.18, SQLite 3.53.1, DuckDB 2.0.0) executes 35 cases. Of these, 16 are instances of the eight witnesses (C1 on two engines, C6 on seven normalizations and the late-arrival variant of C7 are counted separately) and 19 are controls. Every classification asserted in the code holds, and the script exits with status 0 only in that event. C1 runs on both SQLite and DuckDB, and both return no row for the null amount under the weak predicate. A PostgreSQL run was not performed, so C1 supports a statement about two embedded engines and says nothing about others. The three-valued logic of SQL nulls is documented in the formal semantics of SQL~\cite{Guagliardo2017SQL}, and C1 is a pedagogical instance of it. For C8 the inferred rule is the set of values seen in a hand-written sample, and it rejects both invalid values (2 of 2) and one of the three valid values (1 of 3). These are counts in a constructed case and not rates of any method, and a witness that uses an actual pattern-inference rule remains to be built. The execution record and the output are part of the artifact. A second run on macOS (Python 3.9.6, SQLite 3.54.0, DuckDB 1.4.5) on 6 December 2026 reproduced all 35 classifications.

\subsection{Scope}
\label{S-sec:witnesses:scope}

Every assertion is true by construction of small data. That is sufficient to refute an unrestricted implication and insufficient to measure anything. Model parameters for snapshot semantics are limited to an event log with event and ingestion times. Change data capture offsets, watermarks and slowly changing dimensions are not implemented.

%% file: app/s08_llm.tex
\section{Automated, Inferred and LLM-Assisted Rule Generation}
\label{S-sec:llm}

Automated generation moves the source of expected behavior from a person to a procedure. A rule may be inferred from data (A5), or proposed by a model from text, metadata, samples, code or prompts (A6). In both cases the rule is a proposal until an authorized reviewer, with the information needed for the decision, accepts it (Section~\ref{S-sec:taxonomy:authority}). We ask what evaluations of such procedures report and what a pass of a generated rule would establish. The corpus holds 16 records coded A6 (Section~\ref{S-sec:taxonomy:matrix}), and the studies discussed here are the ones for which at least an abstract was read.

\subsection{What a Generated Rule Can Establish}
\label{S-sec:llm:pass}

A rule inferred to be consistent with a batch $D$ accepts $D$ by construction. Acceptance of $D$ therefore carries no information about the rule. Evidence appears only when the rule is applied to data it did not see, and its meaning then depends on whether $D$ was representative ($A_\text{rep}$) and whether the rule was authorized ($A_\text{auth}$). Witness C8 shows the failure mode on the false-rejection side: a domain inferred from a sample rejects a valid value that the sample did not contain. In that constructed case the rule rejects both invalid values and one of three valid values, which are counts and not rates, but they show why reporting detection alone would make the rule look adequate. Proposition~2 bounds the opposite side: a rule that rarely rejects valid data detects a requirement-relevant difference only to the extent that its observation distributions differ for the two cases.

The practical consequence is a list of reading dimensions that we draw from the model: a comparator, an evaluation unit held out from generation, a measure of false rejection of valid data, a measure of marginal detection over a baseline, and a measure of human effort. We use them only to read the evaluations in Table~\ref{S-tab:llm}; the cited authors did not design their studies against them.

\subsection{Evaluation Designs in the Studies Read}
\label{S-sec:llm:designs}

Table~\ref{S-tab:llm} is an illustrative set and not a systematic sample, because the core query had no generation block. It holds the records coded A6 for which an evaluation design could be read (Gargouri and Reza, Alexander et al., Chen et al.\ for PrismaDV, Glock et al.\ and Akella et al.) and two learners of rules from table corpora, Song and He and Auto-Test, for which an extraction entry from a full text exists. Other A5 records, for example SCODED, are not tabulated because no evaluation entry was read. Tang et al.\ and Chopra et al.\ are coded A6 from abstracts but could not be located and are not tabulated. Each cell carries a basis marker: \textsuperscript{a} abstract, \textsuperscript{e} extraction entry from a full text, \textsuperscript{f} full text read through a fetch tool for this review. ``ns'' means not stated in the material read and does not mean that the study lacks the element.

\begin{table*}[!t]
\caption{Evaluation designs of seven studies that generate or infer data-validation rules. Markers: a abstract, e extraction entry, f full text; ns: not stated in the material read}
\label{S-tab:llm}
\centering\footnotesize
\setlength{\tabcolsep}{3.5pt}
\renewcommand{\arraystretch}{1.05}
\begin{tabular}{@{}>{\raggedright\arraybackslash\hspace{0pt}}p{0.120\linewidth}>{\raggedright\arraybackslash\hspace{0pt}}p{0.193\linewidth}>{\raggedright\arraybackslash\hspace{0pt}}p{0.172\linewidth}>{\raggedright\arraybackslash\hspace{0pt}}p{0.219\linewidth}>{\raggedright\arraybackslash\hspace{0pt}}p{0.156\linewidth}@{}}
\toprule
Study & Comparator & Evaluation data & False alarms on valid data & Human evaluation or effort \\
\midrule
Gargouri and Reza~\cite{Gargouri2026ELT} (self-citation, preprint) & Manual-only baseline; expanded manual suite; manual plus LLM\textsuperscript{a} & Three anomaly batches, 16 injected anomalies, one domain\textsuperscript{a} & ns\textsuperscript{a} & 25 LLM items audited by hand\textsuperscript{a} \\
Alexander et al.~\cite{Alexander2023LLMTests} (preprint) & Expert-written test suite\textsuperscript{e} & 96 prompt conditions, 2 models, a 9.2-million-row donations dataset\textsuperscript{e} & Not reported\textsuperscript{e} & Three human raters\textsuperscript{e} \\
Chen et al.~\cite{Chen2026PrismaDV} (PrismaDV, preprint) & Deequ, TFDV, zero- and few-shot LLM prompting, two agents, three outlier detectors\textsuperscript{f} & Two benchmarks, 60 tasks, five datasets\textsuperscript{a} & Counted: 63 clean decisions in one benchmark and 827 in the other; 112 false alarms for PrismaDV with one model and 693 for Deequ on the 827\textsuperscript{f} & Not measured\textsuperscript{f} \\
Glock et al.~\cite{Glock2026LeDQeR} (preprint) & None named\textsuperscript{a} & ``Various datasets,'' unnamed\textsuperscript{a} & ns; filters for correctness and generalizability\textsuperscript{a} & ns\textsuperscript{a} \\
Akella et al.~\cite{Akella2025TabularLLM} (preprint) & None named\textsuperscript{a} & Benchmark datasets, unnamed\textsuperscript{a} & ns\textsuperscript{a} & ns\textsuperscript{a} \\
Song and He~\cite{Song2021AutoValidate} (no LLM) & Deequ, TFDV, Potter's Wheel, XSystem, FlashProfile\textsuperscript{e} & Enterprise and government table corpora, 1,000-column benchmarks\textsuperscript{e} & Precision 0.961 and 0.963 on pattern-applicable cases, with false alarms entering precision; TFDV and Deequ false alarms on over 90\% and over 20\% of string columns\textsuperscript{e} & User study with 5 programmers, 3 succeeded\textsuperscript{e} \\
Chen et al.~\cite{Chen2025AutoTest} (Auto-Test, no LLM generation) & Sherlock, Doduo, Auto-Detect, Katara, GPT-4 variants, commercial tools\textsuperscript{e} & Two benchmarks of 1,200 columns each, 9 cleaning datasets\textsuperscript{e} & False-positive budget 0.1; benchmark rate not reported in the main text\textsuperscript{e} & None reported\textsuperscript{e} \\
\bottomrule
\end{tabular}
\end{table*}

The self-citation row reports 7 of 16 injected anomalies detected by a manual-only baseline and 16 of 16 by both an expanded manual suite and a manual-plus-LLM suite, with 9 of 25 LLM items useful, 4 redundant and 12 of low value; the audit used the batches that produced the items, and the ceiling of 16 of 16 means the design cannot show whether the LLM adds anything beyond the expanded suite. Counts over this set describe the seven rows read at the stated bases and not the literature, and they are not comparable across bases. A comparator is named in 5 of the 7 (Gargouri and Reza, Alexander et al., PrismaDV, Song and He, Auto-Test); the abstracts of Glock et al.\ and Akella et al.\ name none. A measured count or rate of false alarms on valid data is reported in 2 of the 7: PrismaDV counts them on clean decisions, and Song and He fold them into precision. A human evaluation or effort measure is reported in 3 of the 7 (an audit of 25 items, three human raters, and a user study of 5 programmers). We draw no further count-based conclusion. That an abstract names no baseline may reflect its length and not the paper, and the rows read at abstract level may report more in the full text, so these counts could change.

Related precedents come from software testing. Dinella et al.\ evaluate a neural oracle generator against two test-generation tools and report false-positive rates~\cite{Dinella2022TOGA}. Argus verifies LLM-generated query-pair oracles with a SQL solver~\cite{Mang2025Argus}, and generated assertions for machine-learning notebooks are evaluated with mutation kill and a user study~\cite{Yao2025NBTest}. Rehberger et al.\ separate the level of rule-creation automation from measurement capability, which keeps automation from being read as adequacy~\cite{Rehberger2026Tools}. Glock et al.\ screen LLM-derived rules for executability, correctness, generalizability and redundancy~\cite{Glock2026LeDQeR}. Such a screen reduces rejected valid data only to the extent that it is independent of the generator.

\subsection{Implication for Evaluation}
\label{S-sec:llm:implication}

A generated rule that is evaluated on its source batch, against no comparator and with no count of false rejections, supports the statement that the rule is consistent with the batch. It does not support a statement about usefulness. A held-out batch, a named baseline, joint reporting of detection and false rejection, and reviewer time per item would change this (Section~\ref{S-sec:agenda}).

%% file: app/s09_implications.tex
\section{Design Implications}
\label{S-sec:implications}

We derive the implications below from the model of Section~\ref{S-sec:framework}, the witnesses of Section~\ref{S-sec:witnesses} and the evidence of Sections~\ref{S-sec:evidence} and~\ref{S-sec:llm}. They are obligations a reviewer can check, not measured improvements, and they have not been tested with practitioners.

\subsection{Report What a Pass Depends On}

A pass should carry the requirement it is meant to support, the identity and authority of any reference, the snapshot or cutoff identifiers of compared data, the null and type semantics assumed, and the normalization applied together with the consumer equivalence it is believed to preserve. Table~\ref{S-tab:report} maps each field to the assumption of Eq.~(\ref{S-eq:inference}) that it makes examinable. A reviewer who cannot fill a field has found an assumption that the check does not support, or has a hypothesis to test. No witness exercises $A_\text{rel}$. The record can be a small structured object that a tool emits next to its outcome; for witness C1 a minimal form is

{\footnotesize\begin{verbatim}
{"requirement": "amount present and >= 0",
 "observation": "rows where NOT(amount>=0)",
 "assumptions": {"sem": "nulls not handled"},
 "outcome": "pass", "policy": "release"}
\end{verbatim}}
\noindent in which the recorded assumption already shows that the pass does not support the requirement. We did not check which of these fields the result formats of common tools record.

\begin{table}[!t]
\caption{Fields of a pass report and the assumption each exposes}
\label{S-tab:report}
\centering\footnotesize
\begin{tabular}{@{}>{\raggedright\arraybackslash}p{3.5cm}>{\raggedright\arraybackslash}p{1.6cm}>{\raggedright\arraybackslash}p{2.2cm}@{}}
\toprule
Field & Assumption & Witness \\
\midrule
Requirement identifier & $R$ & all \\
Observed quantities and their resolution & $A_\text{obs}$ & C2, C3, C4 \\
Reference identity and authority & $A_\text{ref}$, $A_\text{auth}$ & C5, C8 \\
Snapshot or cutoff identifiers & $A_\text{snap}$ & C7 \\
Null and type semantics & $A_\text{sem}$ & C1 \\
Population and sample description & $A_\text{pop}$, $A_\text{rep}$ & C8 \\
Relation and its preconditions & $A_\text{rel}$ & none \\
Normalization and equivalence & $A_\text{norm}$ & C6 \\
\bottomrule
\end{tabular}
\end{table}

\subsection{Keep Roles Separate}

The oracle, the mechanism and the release policy answer different questions (Section~\ref{S-sec:framework:defs}).  The outcomes unknown, unavailable and skipped should not be collapsed into pass, because a check that did not run establishes nothing about the data. Which of them a release gate may accept is a policy decision and belongs in the record of the policy.

\subsection{Make Authority Explicit}

An inferred or generated rule should be marked as a proposal until a named role accepts it with the information needed for the decision. Acceptance without that information is a policy event and not a test result (Section~\ref{S-sec:taxonomy:authority}). Where a reference is another system, its authority should be stated, since agreement with an unjustified reference supports consistency only.

\subsection{Prefer Independent Expected Values and Joint Observations}

The witnesses are repaired in three ways. Witness C5 passes because candidate and reference share an error, and it fails once the expected value comes from an independent source. Witnesses C2, C3 and C4 pass because the observation discards entity assignment, multiplicity or the joint relation, and each is repaired by observing the discarded distinction. Witness C7 is repaired by aligning the snapshot or cutoff identifier. Richer observation may cost more computation and design effort, and Proposition~1 explains why the cost cannot be avoided: a distinction the observation discards cannot be recovered from the acceptance rule.

\subsection{Evaluate Checks with Controls}

Every witness in the artifact has at least one control on which the weak check and the requirement agree. A check evaluation that reports only injected-error detection cannot show whether the check rejects valid data. Evaluations should report detection and false rejection together, and should state the evaluation unit held out from rule generation.

%% file: app/s10_agenda.tex
\section{Research Agenda}
\label{S-sec:agenda}

Each item below states a question, the reason it follows from the evidence of this review, and a hypothesis or open question that a study could address. The evidence reviewed here settles none of them. Cell counts refer to the 126 coded records and are provisional.

\subsection{Prevalence of Shared-Fault References}

Witness C5 shows that agreement with a reference supports accuracy only when the reference is justified. The coded set contains 21 records with a cross-data reference (A2), and in the abstracts and entries we read none reports how often the reference shares logic with the candidate. A study could sample reconciliation jobs, trace the lineage of both sides and measure the share that depend on common upstream computation. A hypothesis is that the share is not negligible, and lineage tools~\cite{Herschel2017Provenance} could supply the tracing.

\subsection{Requirement-Level Fault Benchmarks}

In the 126 coded records, 19 are empirical studies of any design and 71 are system papers, and the coding does not separate controlled evaluations. A benchmark that injects faults with known requirement-level labels, including valid variation that a check should accept, would allow detection and false rejection to be measured together. Jenga~\cite{Schelter2021Jenga} and the corruption designs cited in Section~\ref{S-sec:evidence:ml} are starting points. A hypothesis is that rankings of checks change when false rejection is included.

\subsection{Metamorphic Relations for Pipeline Data}

\emph{Hypothesis to test:} structural or metamorphic relations (A4) are rarely stated on scalar, marginal or joint (relational) observations of pipeline data, where they would add a check that does not depend on a reference. \emph{Coding basis:} the A4 row holds 10 of the 126 coded records (9 of 115 without the uncited ones), all coded with cross-execution observation, and none with a scalar, marginal or joint observation. Three of the 10 concern general software testing and seven concern data processing, among them MetaCDP, whose abstract reports ten relations on an e-commerce pipeline without saying which properties of the outputs they compare~\cite{Rehman2024MetaCDP}. Two codes were revised from verbatim abstracts after the first coding: Wu et al.\ moved from A1 to A4 with A1 secondary, because the revised abstract describes relations that outputs of transformed workloads must satisfy, including aggregate decomposition~\cite{Wu2026DiscPBT}, and Moran et al.\ (2018), previously uncoded, was coded A4 at low confidence because the abstract describes detection without an expected output~\cite{Moran2018Automatic}. The coding is by one assessor, 187 of the 250 records were coded from an abstract, and 3 of the 9 metamorphic-testing records are not classified (two SQL-testing papers whose abstracts do not state the oracle, and one without retrievable text), so the empty cell may reflect what abstracts report and may change.

\emph{Targeted follow-up search.} Because the cell rests on abstracts, a targeted web search for studies of metamorphic relations on data systems was run after the screening. It was outside the screened corpus and the protocol, read abstracts only, and is not counted in the 250 records, Fig.~\ref{S-fig:matrix} or any count above. It surfaced five new studies: a bioinformatics pipeline~\cite{Troup2016Cloud}, a specification formalism for big-data properties~\cite{Asteasuain2022Formalism}, relation generation for query-based systems~\cite{Segura2022Generation}, an industrial data analytics product~\cite{Jarman2017Adobe} and a query-based web application~\cite{Tu2025InputRelation}. Their abstracts appear to state no relation on a scalar, marginal or relational observation; where an observation is stated, it is a full output or a result set. Two are near-misses that need body-text checks: the aggregate decomposition of Wu et al.\ and the relations of Jarman et al.\ on detected anomalies. These readings do not refute the empty cell, and the studies test processing software and not the acceptance of production data. A test would read the full texts of the A4 records and ask which relations hold under ties, partial overlap and floating-point reordering.

\subsection{Evaluation of Generated Rules with Held-Out Data}

Among the seven rows of Table~\ref{S-tab:llm}, a comparator is named in 5, a measured count or rate of false alarms on valid data is reported in 2 (PrismaDV and Song and He), and a human evaluation or effort measure in 3, in forms that differ from study to study. A shared protocol that fixes a held-out batch, a named baseline and the reporting of detection, false rejection and reviewer time would make results comparable. Whether generated rules add detection over a well-built manual suite is an open question, and the one design we examined in detail cannot answer it because both suites reached the ceiling.

\subsection{Snapshot Semantics and Change Capture}

Witness C7 shows that a faithful target can fail a comparison taken at another version. Our search did not target change data capture, watermarks or late arrival, so we cannot say how the literature treats them as oracle preconditions. A targeted search should come first, followed by a formalization of aligned comparison over an event log.

\subsection{Cost of Human Authorization}

Authority moves a proposal to a requirement only with adequate information. Effort measures appear in some studies, for example an audit of 25 generated items and a user study with 17 developers, but not on a common footing. A study could vary the information shown to a reviewer and report acceptance quality and time per item.

\subsection{Outcome Vocabulary and Release Policy}

Tools use pass and fail, and some add warning. The framework distinguishes unknown, unavailable and skipped. A study could check whether collapsing these outcomes changes release decisions in practice.

\subsection{Completing the Evidence Base}

The matrix covers 126 of 250 records by one assessor, 108 records are not classifiable and 16 have no retrievable text. A second coder, a published agreement result, a full-text re-check of the core reviews and the unrun query families would show whether the empty cells persist. The multiset column is empty partly by construction and is the first place to read full texts.